\documentclass{article}

\usepackage{arxiv}
\renewcommand{\headeright}{}
\renewcommand{\undertitle}{}
\renewcommand{\shorttitle}{Risk-Aware Bayesian Experimental Design}
\usepackage[utf8]{inputenc}
\usepackage[T1]{fontenc}
\usepackage{amsmath}
\usepackage{amssymb}
\usepackage{amsthm}
\usepackage{aliascnt}
\usepackage{bm}
\usepackage{array}
\usepackage{enumitem}
\usepackage{microtype}
\usepackage{graphicx}
\usepackage{float}
\usepackage[numbers,sort&compress]{natbib}
\usepackage{hyperref}
\usepackage{url}
\usepackage{doi}
\usepackage{algorithm}
\usepackage{algorithmic}
\usepackage[capitalise,noabbrev]{cleveref}

\numberwithin{equation}{section}
\numberwithin{algorithm}{section}
\makeatletter
\def\thm@space@setup{\thm@preskip=8pt plus 2pt minus 2pt \thm@postskip=\thm@preskip}
\makeatother
\theoremstyle{plain}
\newtheorem{proposition}{Proposition}[section]
\newaliascnt{lemma}{proposition}
\newtheorem{lemma}[lemma]{Lemma}
\aliascntresetthe{lemma}
\theoremstyle{definition}
\newaliascnt{definition}{proposition}
\newtheorem{definition}[definition]{Definition}
\aliascntresetthe{definition}
\theoremstyle{remark}
\newaliascnt{remark}{proposition}
\newtheorem{remark}[remark]{Remark}
\aliascntresetthe{remark}

\newcommand{\design}{\xi}
\newcommand{\param}{\theta}
\newcommand{\Param}{\Theta}
\newcommand{\pdf}{p}
\newcommand{\EE}{\mathbb{E}}
\newcommand{\RR}{\mathbb{R}}
\newcommand{\PP}{\mathbb{P}}
\newcommand{\QQ}{\mathbb{Q}}
\newcommand{\DKL}{D_{\mathrm{KL}}}
\newcommand{\upost}{u^{\mathrm{post}}}
\newcommand{\uposthat}{\hat{u}^{\mathrm{post}}}
\newcommand{\uscore}{u^{\mathrm{score}}}
\newcommand{\ulik}{u^{\mathrm{lik}}}
\newcommand{\noise}{\mathcal{E}}
\newcommand{\Normal}{\mathcal{N}}
\newcommand{\dd}{\mathop{}\!\mathrm{d}}
\newcommand{\designset}{\Xi}
\DeclareMathOperator*{\argmax}{arg\,max}
\DeclareMathOperator{\tr}{tr}
\DeclareMathOperator{\Var}{Var}
\DeclareMathOperator{\Cov}{Cov}
\newcolumntype{L}[1]{>{\raggedright\arraybackslash}p{#1}}
\DeclareMathOperator{\CVaR}{CVaR}
\DeclareMathOperator*{\esssup}{ess\,sup}
\DeclareMathOperator*{\essinf}{ess\,inf}

\title{Conditional Value-at-Risk Information Gain\\ for Risk-Aware Bayesian Optimal Experimental Design}

\author{
  Ellen Meyer
  \thanks{Mechanical Engineering, University of Michigan
    (\texttt{ecmeyer@umich.edu}).}
  \And
  Caleb Dahlke
  \thanks{Aerospace Engineering, University of Michigan
    (\texttt{cdahlke@umich.edu}).}
  \And
  Xun Huan
  \thanks{Mechanical Engineering, University of Michigan
    (\texttt{xhuan@umich.edu}, \url{https://uq.engin.umich.edu/}).}
}

\hypersetup{
  pdftitle={Conditional Value-at-Risk Information Gain for Risk-Aware Bayesian Optimal Experimental Design},
  pdfauthor={Ellen Meyer, Caleb Dahlke, Xun Huan},
  bookmarksdepth=2
}

\date{}

\begin{document}

\maketitle

\begin{abstract}
Bayesian optimal experimental design typically maximizes the expected information gain (EIG), which averages the information gain over all possible outcomes. However, a design that is highly informative on average can still have a sizable chance of an uninformative outcome. We propose a risk-aware criterion, the conditional value-at-risk (CVaR) information gain, or CVaR-IG, which averages the information gain over the least informative $1-\alpha$ fraction of outcomes. We show that the CVaR-IG is also the smallest mean information gain over all models obtained from reweighting the prior and likelihood within a bound set by $\alpha$. We develop a nested Monte Carlo estimator with different sample reuse strategies, and we bound its bias from below and its variance from above. Setting $\alpha=0$ also gives an estimator of the EIG. With full sample reuse, our estimator has the same bias as the standard nested Monte Carlo estimator and a lower variance in all our examples. We demonstrate our approach on a linear-Gaussian benchmark, a nonlinear test problem, and a sensor placement problem for contaminant source detection in domains obstructed by buildings.
\end{abstract}

\keywords{
  Bayesian experimental design, expected information gain, average value-at-risk, superquantile, coherent risk measures, distributional robustness, nested Monte Carlo
}

\section{Introduction} \label{s:intro}
Experiments are central to scientific research, and they are often
expensive, time-consuming, or difficult to perform. Optimal experimental design
(OED)~\cite{Fedorov1972,Pukelsheim2006,Atkinson2007} provides a
framework to identify the experimental conditions that produce the
most valuable data. In Bayesian
OED~\cite{Chaloner1995,Ryan2016,Alexanderian2021,Rainforth2024,Huan2024},
a utility function quantifies the value of each possible outcome, and the
design is chosen to maximize the \emph{expected}
utility~\cite{Raiffa1961,Lindley1972}. For an experiment whose goal is
to infer unknown parameters, a widely used utility is the information
gain, i.e., the Kullback--Leibler (KL) divergence from the prior to
the posterior. Its expectation over possible experimental outcomes is
then the \emph{expected information gain} (EIG)~\cite{Lindley1956},
which equals the mutual information between the parameters and the
data.

\begin{figure}[htbp]
    \centering
    \includegraphics[width=0.6\textwidth]{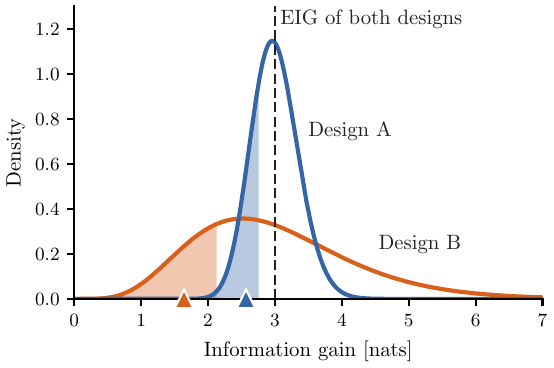}
    \caption{Densities of the information gain for two hypothetical designs with the same EIG (mean; dashed line). The shaded areas mark the worst quarter of the outcomes of each design, and the triangles mark the averages over these outcomes.}
    \label{f:comparison}
\end{figure}

The EIG averages over all possible outcomes an experiment could
produce, while the experiment, when carried out, will only realize one
of them. \Cref{f:comparison} shows the distributions of the
information gain for two hypothetical designs with the same EIG
(mean).
The information gain under design A stays close to the
EIG, and that under design B can be much larger or much smaller. Using the
EIG would rank the two designs as equal, although design B carries a
sizable chance of an uninformative experiment. In this paper, we use
\emph{risk} to refer to the possibility of such uninformative
outcomes. This risk is particularly undesirable when, for example,
there is only one chance to conduct the experiment, or when an
uninformative outcome would have serious consequences for safety or
security.

Risk-aware OED replaces the expectation with a risk measure that
emphasizes unfavorable outcomes. One such measure is the conditional
value-at-risk (CVaR)~\cite{Rockafellar2000,Rockafellar2002}, also
called the superquantile~\cite{Rockafellar2013}, which averages the
worst outcomes and is well established in optimization under
uncertainty
\cite{Kouri2016}. In
classical OED,
CVaR
has been applied to functionals of the Fisher information
matrix~\cite{Valenzuela2015,Sternmullerova2018,Kusumo2022}
and prediction variance
over the input domain~\cite{Kouri2022}. In Bayesian OED, existing approaches apply risk
measures to different quantities. Jakeman et~al.~\cite{Jakeman2026}
developed a goal-oriented framework that describes the posterior
uncertainty in a quantity of interest with a deviation measure (e.g., standard deviation) and applies a risk measure (e.g., CVaR)
to this deviation over the possible data. The information gain is thus not covered by their framework.
Go et~al.~\cite{Go2026} applied risk
functionals such as CVaR to the constraints of a decision problem that
is solved under the posterior. Shen and Huan~\cite{Shen2026} kept the
information gain utility and penalized its variance. A related
line of work seeks robustness to model errors. Go and
Isaac~\cite{Go2022} maximized a relaxation of the worst-case EIG over
a KL ball around the prior, and Chowdhary et~al.~\cite{Chowdhary2026}
maximized a Laplace-based approximation of the worst-case EIG over
uncertain elements of an inverse problem. Attia
et~al.~\cite{Attia2025} developed a worst-case approach for A-optimal
designs. Abdulsamad et~al.~\cite{Abdulsamad2026} considered a KL
ambiguity set around the joint distribution of the parameters and
data, and showed that the resulting criterion is also an exponential
risk average of a R\'enyi information gain.
Other work
also studied designs when the data come from a model that differs from
the one used for inference~\cite{Overstall2022,Catanach2023}.

In this paper, we retain the information-theoretic formulation of
Bayesian OED and focus on experiments whose goal is to infer the
parameters. The information gain reflects the entire posterior
distribution and is invariant to reparameterization. When an experiment targets a specific prediction, a
goal-oriented criterion~\cite{Attia2018,Wu2023,Zhong2026,Jakeman2026} can also be defined instead.

Making this formulation risk-aware brings three questions. The first
is how to penalize uninformative outcomes. For instance, a variance
penalty treats deviations above and below the mean symmetrically, so
the mean--variance criterion also penalizes outcomes that are more
informative than average, even though they are desirable.
Furthermore, it is not a coherent measure of
risk~\cite{Artzner1999}. The second question is which random variable the risk measure
should act on. The EIG is the mean of the information gain, but also
of the log-ratio of posterior to prior, and of the KL divergence from
the evidence to the likelihood. These random variables have different
tails, so replacing the mean with a risk measure generally leads to
different criteria. The third question is computation. For a nonlinear
model, the information gain generally has no closed form, and each
value requires a nested estimate~\cite{Ryan2003,Huan2013,Beck2018} of
the evidence inside a logarithm. The errors of these inner estimates
then enter the estimate of the tail. Nested estimation of
CVaR~\cite{Gordy2010,Giles2019,Zhang2022} has been studied in
financial risk management, where the inner quantity is a conditional
expectation. The information gain, however, is a nonlinear function
of several such expectations.

We propose the \emph{CVaR information gain} (CVaR-IG), a design
criterion that applies CVaR to the information gain and thus averages
it over the least informative outcomes. A risk level $\alpha$
determines the fraction of outcomes in this average, so the CVaR-IG
generalizes the EIG to a range of risk levels, from the EIG at $\alpha
= 0$ to the worst-case information gain as $\alpha \to 1$. At
$\alpha = 0.75$, for example, it averages over the worst quarter of
the outcomes and equals 2.6 nats for design A and 1.6 nats for design
B in \cref{f:comparison}. Because CVaR is coherent, the CVaR-IG also
has a robustness interpretation. It equals the smallest mean of the
information gain when the data come from a perturbed model, over all
models obtained by reweighting the prior and likelihood within a
bound determined by $\alpha$. Maximizing the CVaR-IG therefore selects
the design with the highest guaranteed mean information gain. This
interpretation also shows what changes when CVaR is applied to the
other random variables whose mean is the EIG.
CVaR of the log-ratio and CVaR of the evidence-to-likelihood KL divergence also penalize errors of the posterior, since their means under a perturbed model decrease when the experimenter's posterior is far from the perturbed one. The
CVaR-IG measures how much the data change the experimenter's beliefs.

To
compute the CVaR-IG, we develop a nested Monte Carlo estimator that
reuses one set of model evaluations for all inner estimates and all
risk levels. The estimator also has an unexpected benefit at $\alpha =
0$, where the CVaR-IG equals the EIG and the estimator takes a form
used by Ryan et~al.~\cite{Ryan2014}. It has the same bias as the
standard nested Monte Carlo estimator of the EIG
and a lower variance in all our examples.

Our main contributions are as follows.
\begin{itemize}
    \item We formulate the CVaR-IG, a risk-aware, information-theoretic
      criterion for Bayesian OED. We show that it is a guaranteed mean
      information gain under bounded reweighting of the prior and the
      likelihood, and we characterize how it differs from CVaR of the
      other random variables whose mean is also the EIG.
    \item We develop a nested Monte Carlo estimator with sample
      reuse, which provides CVaR-IG at every risk level from
      the same samples.
    \item We compare the estimator at $\alpha = 0$ with standard nested
      Monte Carlo for the EIG. We show that the two have the
      same bias under full sample reuse, and the variance of nested
      Monte Carlo is $1.4$ to $36$ times as large at the optimal
      designs in our examples.
    \item We bound the bias of the estimator from below and variance
      from above, and examine numerically how both depend on the sample
      size, risk level, and sample reuse.
    \item We demonstrate the CVaR-IG on a linear-Gaussian benchmark,
      a nonlinear test problem, and a sensor placement problem for
      contaminant source detection in domains obstructed by buildings. We compare its designs with those
      based on the EIG, mean--variance risk, and the posterior
      standard deviation, and test them under misspecified priors.
\end{itemize}

In this paper, \cref{s:background} reviews Bayesian
OED and risk measures, \cref{s:problem_form} presents CVaR-IG and
its interpretation, \cref{s:num_methods} develops the estimator and
analyzes its bias and variance, \cref{s:num_experiments} reports the
numerical results, and \cref{s:conclusions} concludes and discusses
future work.

\section{Background} \label{s:background}

\subsection{Expectation-based Bayesian OED} \label{s:eu_oed}
Let $\Param\in \RR^p$ denote the unknown parameters, with prior density $\pdf(\param)$, and let $\design \in \designset$ denote the design, which sets the conditions of an experiment.
A common model for the observation $Y\in\RR^n$ is
\begin{equation} \label{e:model}
    Y = G(\Param, \design) + \noise,
\end{equation}
where $G$ is a deterministic forward model and $\noise$ is observation noise independent of $\Param$, often Gaussian. The likelihood $\pdf(y|\param,\design)$ is then the density of $\noise$ evaluated at $y - G(\param,\design)$. While our examples use \eqref{e:model} with Gaussian noise, the methods in this paper apply more generally to any model that lets us sample $\Param$ from the prior, simulate $Y$ given $\Param$, and evaluate the likelihood $\pdf(y|\param,\design)$. After observing $Y = y$, Bayes' rule updates the prior to the posterior
\begin{equation} \label{e:Bayes}
    \pdf(\param|y,\design) = \frac{\pdf(y|\param,\design)\,\pdf(\param)}{\pdf(y|\design)},
\end{equation}
where the evidence $\pdf(y|\design) = \int \pdf(y|\param,\design)\,\pdf(\param) \dd\param$ normalizes the posterior.

The decision-theoretic approach~\cite{Raiffa1961,Lindley1972,Chaloner1995} measures the value of an experiment with a utility function $u(\design,y,\param)$. The data and the parameters are unknown when the design is chosen, so the utility is random. The \emph{expected-utility} criterion averages it over the joint distribution of $Y$ and $\Param$,
\begin{equation} \label{e:big_u}
    U(\design) = \EE_{Y,\Param|\design}[u(\design,Y,\Param)],
\end{equation}
and an optimal design maximizes it,
\begin{equation} \label{e:opt_eu}
    \design^* \in \argmax_{\design \in \designset} U(\design).
\end{equation}

The information gain utility is the KL divergence from the prior to the posterior,
\begin{equation} \label{e:KL}
    \upost(\design,y) = \DKL(\pdf_{\Param|y,\design}\|\pdf_{\Param}) = \int \pdf(\param|y,\design) \log \frac{\pdf(\param|y,\design)}{\pdf(\param)} \dd\param.
\end{equation}
This utility depends on $y$ and $\design$ only. It is large when the observation moves the posterior far from the prior. Substituting \eqref{e:KL} into \eqref{e:big_u} gives the EIG~\cite{Lindley1956}, which has several equivalent forms through Bayes' rule,
\begin{equation} \label{e:EIG}
\begin{aligned}
    U(\design) &= \EE_{Y|\design}\left[\DKL(\pdf_{\Param|Y,\design}\|\pdf_{\Param})\right] \\
    &= \EE_{Y,\Param|\design}\left[\log \frac{\pdf(\Param|Y,\design)}{\pdf(\Param)}\right]
    = \EE_{Y,\Param|\design}\left[\log \frac{\pdf(Y|\Param,\design)}{\pdf(Y|\design)}\right] \\
    &= \EE_{\Param}\left[\DKL(\pdf_{Y|\Param,\design}\|\pdf_{Y|\design})\right].
\end{aligned}
\end{equation}
The three lines of \eqref{e:EIG} average functions of $Y$, of $(Y,\Param)$, and of $\Param$, respectively, which \cref{s:dro} compares under CVaR. Nested Monte Carlo~\cite{Ryan2003} estimates the EIG for nonlinear models through the log-ratio form in the second line of \eqref{e:EIG}, which needs only an inner estimate of the evidence at each sample. A risk measure of the information gain needs the value of \eqref{e:KL} at each $y$, which is an expectation under the posterior; \cref{s:num_methods} will develop an estimator for it.

\subsection{Risk measures} \label{s:risk}
The expected utility \eqref{e:big_u} is risk-neutral, as it weighs a shortfall below $U(\design)$ the same as an equal excess above it. A risk-aware criterion uses a risk measure in place of the expectation.

\begin{definition}[Risk measure~\cite{Royset2025}]
    A risk measure $\rho$ assigns to a random variable $X$ a number $\rho(X) \in [-\infty,\infty]$ that quantifies its risk, with $\rho(X) = x$ whenever $\PP(X = x) = 1$.
\end{definition}

Risk measures are often introduced following a loss convention, where the random variable $X$ represents a loss and smaller values of $\rho(X)$ are preferred. The choice of $\rho$ encodes the attitude toward risk. A risk-averse $\rho$ satisfies $\rho(X) > \EE[X]$ for every nonconstant $X$, so it assigns a cost to uncertainty, and a risk-seeking $\rho$ satisfies the reverse inequality. Risk-averse measures differ in the outcomes they penalize (\cref{t:risk}). See Rockafellar and Uryasev~\cite{Rockafellar2013} and Grechuk et~al.~\cite{Grechuk2026} for a thorough introduction. A risk measure should also rank random variables in a way that a decision maker would accept~\cite{Royset2025}. The axioms of coherence formalize this requirement, and Delbaen~\cite{Delbaen2002} extended them to general probability spaces.

\begin{definition}[Coherence~\cite{Artzner1999,Royset2025}]
    A risk measure $\rho$ is coherent if, for all random variables $X$, $X_1$, $X_2$,
    \begin{enumerate}[label=(\roman*)]
        \item (constancy) $\rho(X) = a$ whenever $X = a$ almost surely,
        \item (convexity) $\rho((1-\lambda)X_1 + \lambda X_2) \leq (1-\lambda)\rho(X_1) + \lambda\rho(X_2)$ for all $\lambda \in [0,1]$,
        \item (positive homogeneity) $\rho(\lambda X) = \lambda\rho(X)$ for all $\lambda \geq 0$,
        \item (monotonicity) $\rho(X_1) \leq \rho(X_2)$ whenever $X_1 \leq X_2$ almost surely.
    \end{enumerate}
\end{definition}

These axioms originate from finance. Constancy, positive homogeneity, and monotonicity carry over directly to experimental design. For example, suppose one design yields an information gain of 3 or 5 nats with equal probability, and another always yields 2 nats. The mean--variance criterion $\EE[X] - \lambda\Var(X)$ on the information gain $X$ prefers the second design whenever $\lambda > 2$, which violates monotonicity. Convexity rewards diversification in a portfolio and has a less direct meaning for an experiment. Its main role here is to give coherent measures a dual representation. Two further properties are useful in practice. A single parameter should set the level of risk aversion, and the measure should average the whole tail beyond a quantile, which accounts for the size of the worst outcomes. \Cref{t:risk} compares common risk measures against these criteria.

\begin{table}[htbp]
\centering
\small
\caption{Common risk measures in the loss convention, with $\lambda > 0$, $\alpha \in (0,1)$, and $Q_\alpha(X)$ the $\alpha$-quantile of $X$. The coherence column names the axioms a measure violates. See \cite{Rockafellar2013,Royset2025,AhmadiJavid2012} for these properties.}
\label{t:risk}
\renewcommand{\arraystretch}{1.2}
\begin{tabular}{@{}llL{2.8cm}ll@{}}
\hline
Risk measure & $\rho(X)$ & Coherent & Parameter & Tail emphasis \\
\hline
Expectation & $\EE[X]$ & yes & none & none \\
Worst case & $\esssup X$ & yes & none & worst value only \\
Value-at-risk & $Q_\alpha(X)$ & no (convexity) & $\alpha$ & single quantile \\
Mean--variance & $\EE[X] + \lambda\Var(X)$ & no (homogeneity, monotonicity) & $\lambda$ & two-sided spread \\
Mean--deviation & $\EE[X] + \lambda\sqrt{\Var(X)}$ & no (monotonicity) & $\lambda$ & two-sided spread \\
Entropic & $\lambda^{-1}\log\EE[e^{\lambda X}]$ & no (homogeneity) & $\lambda$ & exponential weights \\
Entropic VaR & $\inf_{\lambda>0}\lambda^{-1}\log\frac{\EE[e^{\lambda X}]}{1-\alpha}$ & yes & $\alpha$ & exponential weights \\
CVaR & \eqref{e:SQ_reg} & yes & $\alpha$ & average of upper tail \\
\hline
\end{tabular}
\end{table}

We adopt CVaR~\cite{Rockafellar2000,Rockafellar2002}, also called the expected shortfall or the average value-at-risk~\cite{Royset2025}. It is coherent, averages the upper tail, and has a single parameter, the risk level $\alpha \in (0,1)$.

\begin{figure}[htbp]
    \centering
    \includegraphics[width=0.95\textwidth]{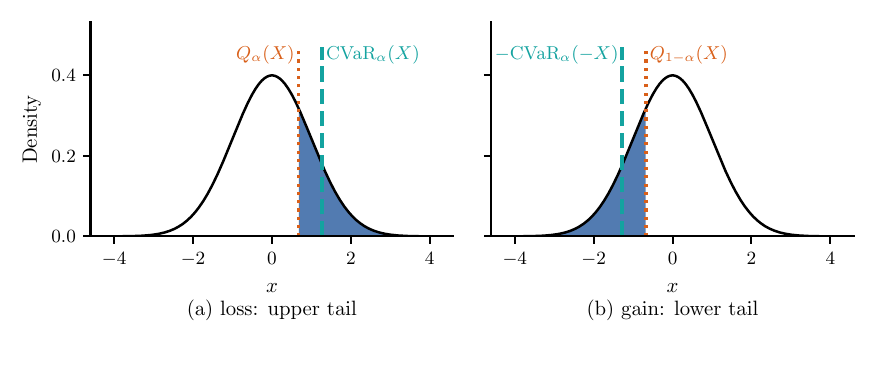}
    \caption{CVaR of a standard normal random variable $X$ at $\alpha = 0.75$. (a) In the loss convention, $\CVaR_\alpha(X)$ (dashed) averages the shaded upper tail above the quantile $Q_\alpha(X)$ (dotted). (b) For a gain, $-\CVaR_\alpha(-X)$ averages the shaded lower tail below $Q_{1-\alpha}(X)$.}
    \label{f:SQ}
\end{figure}

Let $F_X$ be the cumulative distribution function of an integrable random variable $X$ and $Q_\alpha(X) = \min\{x \in \RR \: | \: F_X(x) \geq \alpha\}$ its $\alpha$-quantile. Then
\begin{equation} \label{e:SQ_reg}
    \CVaR_\alpha(X) = Q_\alpha(X) + \frac{1}{1-\alpha}\EE\left[\max\{0, X - Q_\alpha(X)\}\right],
\end{equation}
which equals the conditional expectation $\EE[X|X \geq Q_\alpha(X)]$ when $F_X$ is continuous (\cref{f:SQ}a). The risk level $\alpha$ thus sets the degree of risk aversion. We further set $\CVaR_0(X) = \EE[X]$, the limit as $\alpha \to 0$, and CVaR increases to $\esssup X$ as $\alpha \to 1$. Rockafellar and Uryasev~\cite{Rockafellar2000,Rockafellar2002} showed that CVaR is also the value of a one-dimensional convex minimization,
\begin{equation} \label{e:SQvar}
    \CVaR_\alpha(X) = \min_{\gamma \in \RR} \left\{ \gamma + \frac{1}{1-\alpha}\EE\left[\max\{0, X - \gamma\}\right] \right\},
\end{equation}
which attains its minimum at $\gamma = Q_\alpha(X)$.
As a coherent measure, CVaR also has a dual representation as a worst-case expectation over a set of probability measures~\cite{Artzner1999,Rockafellar2006,Rockafellar2007},
\begin{equation} \label{e:SQdual}
    \CVaR_\alpha(X) = \sup_{\QQ \in \mathcal{Q}_\alpha(\PP_0)} \EE_{\QQ}[X], \qquad
    \mathcal{Q}_\alpha(\PP_0) = \left\{\QQ \ll \PP_0 \: \Big| \: \frac{\dd\QQ}{\dd\PP_0} \leq \frac{1}{1-\alpha}\right\},
\end{equation}
where $\PP_0$ is the probability distribution under which $X$ is defined, and $\EE_{\QQ}$ is the expectation with $\QQ$ in place of $\PP_0$. Each $\QQ$ in the set reweights $\PP_0$ with the weight $\dd\QQ/\dd\PP_0$, which is at most $1/(1-\alpha)$. This representation links risk-aware optimization to distributionally robust optimization~\cite{Pichler2021,Royset2025,Kuhn2025}, with $\mathcal{Q}_\alpha(\PP_0)$ acting as an ambiguity set around $\PP_0$.

For the information gain, large values are desirable and the risk lies in the lower tail. Applying CVaR to the loss $-X$ and changing the sign gives the lower-tail counterpart
\begin{equation} \label{e:SQgain}
\begin{aligned}
    -\CVaR_\alpha(-X) &= \max_{\gamma \in \RR} \left\{ \gamma - \frac{1}{1-\alpha}\EE\left[\max\{0, \gamma - X\}\right] \right\} \\
    &= Q_{1-\alpha}(X) - \frac{1}{1-\alpha}\EE\left[\max\{0, Q_{1-\alpha}(X)-X\}\right] \\
    &= \inf_{\QQ \in \mathcal{Q}_\alpha(\PP_0)} \EE_{\QQ}[X],
\end{aligned}
\end{equation}
which averages the lowest $(1-\alpha)$ fraction of outcomes of $X$ (\cref{f:SQ}b). \Cref{s:problem_form} applies \eqref{e:SQgain} to the information gain, which leads to CVaR-IG.

\section{CVaR of the Information Gain} \label{s:problem_form}
This section defines our risk-aware design criterion and explains why we apply CVaR to the information gain.

\subsection{Problem statement} \label{s:problem_statement}
The EIG averages the information gain \eqref{e:KL} over all outcomes of the experiment. We replace this average with the lower-tail CVaR \eqref{e:SQgain}, which averages only the least informative outcomes. For a risk level $\alpha \in (0,1)$, define
\begin{equation} \label{e:ourSQ}
    U_\alpha(\design) = -\CVaR_\alpha\bigl(-\upost(\design,Y)\bigr),
\end{equation}
where $\upost(\design,Y)$ is the information gain \eqref{e:KL} and $Y$ follows the evidence $\pdf(y|\design)$. We call $U_\alpha(\design)$ the CVaR information gain (CVaR-IG). When the distribution of $\upost(\design,Y)$ is continuous, $U_\alpha(\design)$ equals the conditional expectation
\begin{equation} \label{e:ourSQ_cond}
    U_\alpha(\design) = \EE_{Y|\design}\left[\upost(\design,Y)|\upost(\design,Y) \leq Q_{1-\alpha}\bigl(\upost(\design,Y)\bigr)\right],
\end{equation}
the average information gain over the lowest $(1-\alpha)$ fraction of outcomes of $Y$. A risk-aware optimal design maximizes this quantity,
\begin{equation} \label{e:overall_goal}
    \design_\alpha^* \in \argmax_{\design \in \designset} U_\alpha(\design).
\end{equation}

Through the variational form in \eqref{e:SQgain}, maximizing $U_\alpha$ is itself an expected-utility problem,
with decision variables $(\design,\gamma)$ and utility $\gamma - \max\{0, \gamma - \upost(\design,y)\}/(1-\alpha)$, a nondecreasing concave function of the information gain. The experimenter can interpret $\gamma$ as a target level of information, earned in full when the information gain reaches it and reduced by $1/(1-\alpha)$ per unit of shortfall below it. An optimal target is the quantile $Q_{1-\alpha}\bigl(\upost(\design,Y)\bigr)$, where the unit gain from raising $\gamma$ balances the expected penalty $\PP\bigl(\upost(\design,Y) < \gamma\bigr)/(1-\alpha)$. \Cref{s:optimization} discusses optimizing over $\design$ and $\gamma$ jointly.

\subsection{Dual representations and comparison of the criteria}\label{s:dro}
The lines of \eqref{e:EIG} average three random variables with the same mean. They are (a) the information gain $\upost(\design,Y)$, (b) the log-ratio of posterior to prior, which is the logarithmic score utility~\cite{Bernardo1979},
\begin{equation} \label{e:logratio}
    \uscore(\design,Y,\Param) = \log\frac{\pdf(\Param|Y,\design)}{\pdf(\Param)} = \log\frac{\pdf(Y|\Param,\design)}{\pdf(Y|\design)},
\end{equation}
and (c) the KL divergence from the evidence to the likelihood, $\ulik(\design,\Param) = \DKL(\pdf_{Y|\Param,\design}\|\pdf_{Y|\design})$. The log-ratio depends on $(\Param,Y)$, and the other two are its conditional expectations,
\begin{equation} \label{e:condexp}
    \upost(\design,Y) = \EE[\uscore|Y], \qquad \ulik(\design,\Param) = \EE[\uscore|\Param],
\end{equation}
where we drop the arguments of $\uscore$ and the conditioning on $\design$ to simplify notation. Thus, one may form a risk-aware objective by applying CVaR to any of these three random variables, and each choice reduces to the EIG as $\alpha \to 0$. However, their CVaRs are not equal, even though their expectations are. The log-ratio is also the simplest of the three to estimate (\cref{s:eu_oed}), so our choice of CVaR on $\upost$ in \eqref{e:ourSQ} deserves an explanation.

The dual representation in \eqref{e:SQgain} offers one. It writes a lower-tail CVaR as a worst-case expectation over reweighted versions of the nominal distribution, with weights bounded by $1/(1-\alpha)$. \Cref{p:ambiguity} uses it to write all three criteria as worst-case expectations of the log-ratio. They then differ only in what the weight may depend on: the data for $\upost$, the parameter for $\ulik$, and both for $\uscore$. For our criterion, it also gives a second form, a worst-case expected information gain.

\begin{proposition}[Dual forms and comparison of the lower-tail CVaRs]\label{p:ambiguity}
Fix $\design$ and let $0<\alpha<1$. Assume $\EE[|\uscore|]<\infty$. Let $\mathcal{W}_\alpha$ denote the set of weight (density ratio) functions $w(\param,y)$ that satisfy $0 \leq w \leq 1/(1-\alpha)$ and $\EE[w(\Param,Y)] = 1$, with the expectation taken under the joint distribution $\pdf(\param,y|\design)$. Then the lower-tail CVaRs of $\upost(\design,Y)$, $\uscore$ and $\ulik(\design,\Param)$ have the dual forms
\begin{align}
    U_\alpha(\design) = -\CVaR_\alpha\bigl(-\upost(\design,Y)\bigr) &= \inf_{w \in \mathcal{W}_\alpha} \EE[w(\Param,Y)\,\upost(\design,Y)] \nonumber\\
    &= \inf_{\substack{w \in \mathcal{W}_\alpha\\ w = w(y)}} \EE[w(Y)\,\uscore], \label{e:dual_ig}\\
    -\CVaR_\alpha(-\uscore) &= \inf_{w \in \mathcal{W}_\alpha} \EE[w(\Param,Y)\,\uscore], \label{e:dual_lr}\\
    -\CVaR_\alpha\bigl(-\ulik(\design,\Param)\bigr) &= \inf_{\substack{w \in \mathcal{W}_\alpha\\ w = w(\param)}} \EE[w(\Param)\,\uscore]. \label{e:dual_le}
\end{align}
Consequently,
\[
    -\CVaR_\alpha(-\uscore) \leq \min\bigl\{U_\alpha(\design),\,-\CVaR_\alpha(-\ulik(\design,\Param))\bigr\}.
\]
All three criteria tend to the EIG as $\alpha\downarrow0$.
\end{proposition}

See \hyperref[proof:ambiguity]{Appendix~\ref*{s:proofs_continuous}} for the proof.

\paragraph{Weights as perturbed models}
Each $w \in \mathcal{W}_\alpha$ reweights the joint distribution into $q(\param,y|\design) = w(\param,y)\,\pdf(\param,y|\design)$ and thus defines a perturbed model of the experiment. This $q$ belongs to the ambiguity set $\mathcal{Q}_\alpha(\PP_0)$ of \eqref{e:SQdual} with $w = \dd\QQ/\dd\PP_0$ and $\PP_0$ the joint distribution of $(\Param,Y)$. With the averaged weight $\bar w(\param) = \EE[w(\Param,Y)|\Param = \param]$, a distribution $q$ in the ambiguity set has the prior $q(\param) = \bar w(\param)\,\pdf(\param)$ and the likelihood $q(y|\param,\design) = w(\param,y)\,\pdf(y|\param,\design)/\bar w(\param)$, so a general weight misweights both the prior and the likelihood (the noise model), and with them the posterior. A weight $w(\param)$ misweights the prior and keeps the likelihood, since $q(\param,y|\design) = w(\param)\,\pdf(\param)\,\pdf(y|\param,\design)$. A weight $w(y)$ misweights the distribution of the data and keeps the posterior, since $q(\param,y|\design) = w(y)\,\pdf(y|\design)\,\pdf(\param|y,\design)$. Its prior and likelihood change jointly, in the way that leaves the posterior fixed.

\paragraph{Comparison of the three criteria}
The second infimum in \eqref{e:dual_ig} describes the same criterion as a worst case of the log-ratio $\uscore$ over weights that depend only on $y$, which keep the experimenter's posterior correct under the perturbed model. The infima in \eqref{e:dual_lr} and \eqref{e:dual_le} minimize the same expectation $\EE_q[\uscore]$ over other sets of distributions $q$. To see what this expectation measures, we compare it with the expected information gain under the same $q$. Factoring a distribution in the ambiguity set as $q(\param,y|\design) = q(y|\design)\,q(\param|y,\design)$ gives
\begin{align}
    \EE_q[\upost(\design,Y)] &= \int q(y|\design) \int \pdf(\param|y,\design)\log\frac{\pdf(\param|y,\design)}{\pdf(\param)}\dd\param\dd y, \label{e:Eq_ig}\\
    \EE_q[\uscore] &= \int q(y|\design) \int q(\param|y,\design)\log\frac{\pdf(\param|y,\design)}{\pdf(\param)}\dd\param\dd y. \label{e:Eq_lr}
\end{align}
Both average the experimenter's log-ratio of posterior to prior over the same distribution $q(y|\design)$ of the data and differ in the distribution of $\Param$ given $y$ in the inner integral. In \eqref{e:Eq_ig} it is the experimenter's posterior, and the inner integral equals $\upost(\design,y)$, the information the experimenter obtains from $y$. In \eqref{e:Eq_lr} it is the conditional $q(\param|y,\design)$ of the perturbed model, which describes the parameter values that produce $y$ under $q$. Adding and subtracting $\log q(\param|y,\design)$ shows that the inner integral of \eqref{e:Eq_lr} equals
\begin{equation} \label{e:posterr}
    \DKL(q_{\Param|y,\design}\|\pdf_{\Param}) - \DKL(q_{\Param|y,\design}\|\pdf_{\Param|y,\design}).
\end{equation}
The first term is an information gain measured with the perturbed conditional. The second term measures how far the experimenter's posterior is from that conditional, that is, how wrong the posterior is under $q$. With $q$ the true data-generating model, \eqref{e:Eq_lr} is the expected generalized information gain that Catanach and Das~\cite{Catanach2023} use to assess robustness to model discrepancy, built on the generalized information of Duersch and Catanach~\cite{Duersch2020}.

The three criteria differ in which conditionals $q(\param|y,\design)$ their weights allow, and hence in whether the second term in \eqref{e:posterr} enters. The CVaR of the log-ratio in \eqref{e:dual_lr} allows any weight, so it is the worst-case expected generalized information gain over the ambiguity set. Its infimum favors perturbed models whose conditional of $\Param$ given $Y$ lies far from the experimenter's posterior, so it measures the accuracy of the posterior under misspecification in addition to information. The same term enters \eqref{e:dual_le}, because a weight $w(\param)$ changes the conditional to $q(\param|y,\design) \propto w(\param)\,\pdf(\param|y,\design)$. The second infimum in \eqref{e:dual_ig} restricts the weights to functions of $y$, which keep $q(\param|y,\design) = \pdf(\param|y,\design)$. The first term in \eqref{e:posterr} then becomes $\upost(\design,y)$, the second vanishes, and \eqref{e:Eq_ig} and \eqref{e:Eq_lr} are equal for every such $q$. Our criterion thus measures information only.

Our criterion and the CVaR of the log-ratio therefore take worst cases over the same misweightings of the prior and the likelihood and protect different quantities: the information the experimenter obtains and an information gain net of posterior error. We treat the accuracy of the posterior as a separate concern and apply CVaR to the information gain.

The same decomposition applies to related robust criteria. Go and Isaac~\cite{Go2022} minimize the expectation of the random variable of \eqref{e:dual_le} over a KL ball around the prior, in place of $\mathcal{W}_\alpha$, as an affine relaxation of the worst-case EIG over that ball. In dual form, their objective is the negative of the entropic value-at-risk~\cite{AhmadiJavid2012} of $-\ulik(\design,\Param)$ (\cref{t:risk}), where the KL ball has radius $-\log(1-\alpha)$. They also note a more conservative variant with a KL ball around the joint distribution, which corresponds to \eqref{e:dual_lr}.

\subsection{Robustness and the role of the risk level}\label{s:properties}
The first infimum in \eqref{e:dual_ig} gives our criterion a robustness interpretation. The experimenter computes the posterior and the information gain with the nominal model, so $\upost(\design,y)$ is a fixed function of $y$. When a perturbed model $q$ generates the data, the experimenter's expected information gain is $\EE_q[\upost(\design,Y)] = \int q(y|\design)\,\upost(\design,y)\dd y$, because $\Param$ integrates out. Misweighting of the prior and the likelihood thus affects it only through the distribution of $Y$, that is, how often each outcome $y$ occurs. The first infimum states that $U_\alpha(\design)$ is the smallest of these expected information gains over the ambiguity set. When the distribution of $\upost(\design,Y)$ is continuous, the minimizing weight equals $1/(1-\alpha)$ on the least informative $(1-\alpha)$ fraction of outcomes and zero elsewhere. Every perturbed model in the set therefore gives the experimenter an expected information gain of at least $U_\alpha(\design)$, so our criterion hedges against misweighting of both the prior and the likelihood, and maximizing $U_\alpha$ selects the design with the highest such guarantee. The ambiguity set is defined relative to the nominal model of each design, so the guarantee holds design by design. \Cref{s:num_experiments} tests this guarantee under misspecified priors.

The bound $w \leq 1/(1-\alpha)$ limits how far a perturbed model can depart from the nominal one. No outcome can become more than $1/(1-\alpha)$ times as likely as under $\pdf(\param,y|\design)$, so the set excludes, for example, parameter values outside the support of the prior. A larger $\alpha$ loosens the bound and enlarges the set.

\begin{lemma}[Ordering of $U_\alpha$]\label{l:order}
Under the assumptions of Proposition~\ref{p:ambiguity}, define
\[
    U_0(\design) = \EE[\upost(\design,Y)] \qquad\text{and}\qquad U_1(\design) = \essinf\upost(\design,Y),
\]
where $U_0(\design)$ is the EIG. For $0\leq \alpha\leq \beta\leq1$,
\[
    0\leq U_1(\design)\leq U_\beta(\design) \leq U_\alpha(\design)\leq U_0(\design).
\]
Moreover, $U_\alpha(\design) \to U_1(\design)$ as $\alpha\uparrow1$.
\end{lemma}

See \hyperref[proof:order]{Appendix~\ref*{s:proofs_continuous}} for the proof.

The risk level $\alpha$ thus moves the criterion from the EIG toward the worst-case information gain.

\begin{remark}[Linear-Gaussian model] \label{r:lin_gauss}
Consider $Y = G\Param + \noise$ with a matrix $G$ that depends on $\design$, $\Param \sim \Normal(\mu_{\mathrm{pr}},\Gamma_{\mathrm{pr}})$, and $\noise \sim \Normal(0,\Gamma_{\epsilon})$. The posterior is Gaussian, with a covariance $\Gamma_{\mathrm{post}}$ that depends only on $\design$ and a mean $\mu_{\mathrm{post}}(y)$ that is affine in $y$. The information gain is~\cite{Huan2024}
\begin{equation} \label{e:ig_lg}
    \upost(\design,y) = \frac{1}{2}\left[\log\frac{\det\Gamma_{\mathrm{pr}}}{\det\Gamma_{\mathrm{post}}} + \tr(\Gamma_{\mathrm{pr}}^{-1}\Gamma_{\mathrm{post}}) - p\right] + \frac{1}{2}\bigl(\mu_{\mathrm{post}}(y)-\mu_{\mathrm{pr}}\bigr)^\top\Gamma_{\mathrm{pr}}^{-1}\bigl(\mu_{\mathrm{post}}(y)-\mu_{\mathrm{pr}}\bigr).
\end{equation}
The first term measures the contraction from the prior covariance to the posterior covariance and is the same for every outcome. The second term measures the shift of the posterior mean. It is nonnegative and vanishes at $y = G\mu_{\mathrm{pr}}$, where the data equal their prior prediction and $\mu_{\mathrm{post}}(y) = \mu_{\mathrm{pr}}$. Outcomes near this point have positive probability, so as $\alpha \to 1$ the lower-tail average $U_\alpha(\design)$ tends to the first term. That limit equals the EIG $\frac{1}{2}\log(\det\Gamma_{\mathrm{pr}}/\det\Gamma_{\mathrm{post}})$, which is the D-optimal criterion, minus the expected value ${\frac{1}{2}[p - \tr(\Gamma_{\mathrm{pr}}^{-1}\Gamma_{\mathrm{post}})]}$ of the second term. As the risk level increases, our criterion thus discounts the shift of the mean and keeps the contraction, which every outcome provides. In this model $\ulik(\design,\Param)$ has the same distribution as $\upost(\design,Y)$, so its CVaR equals $U_\alpha(\design)$ for every $\alpha$, and the two criteria can differ only for nonlinear or non-Gaussian models. The log-ratio \eqref{e:logratio} is a quadratic function of $(\Param,Y)$ that is unbounded below whenever $G \neq 0$. Its CVaR therefore tends to $-\infty$ as $\alpha \to 1$ for every such design, so the limiting value does not distinguish among these designs.
\end{remark}

\section{Numerical Methods}
\label{s:num_methods}

In general, $U_\alpha(\design)$ has no closed form, so we estimate it by nested Monte Carlo sampling. The outer samples are outcomes drawn from $\pdf(y|\design)$, and the inner samples estimate the information gain of each outcome. \Cref{s:cvar_forms} shows that three ways of computing the CVaR-IG from the estimated information gains are equivalent. The main cost is usually the evaluation of the model $G$, once per prior sample. \Cref{s:reuse} presents three sampling strategies, from independent samples to full reuse of these evaluations, and \cref{s:b_v_method} bounds the bias and variance of the resulting estimators. \Cref{s:eig_comparison} compares our estimator at $\alpha=0$ with the standard nested Monte Carlo estimator of the EIG, denoted by NMC. \Cref{s:optimization} then discusses optimization over designs.

\subsection{CVaR from estimated information gains}\label{s:cvar_forms}
Let $\uposthat(\design,y^{(i)})$, $i=1,\ldots,N$, be estimates of the information gain for $N$ observations drawn from $\pdf(y|\design)$, and let $\hat{u}_{(1)}\leq\cdots\leq\hat{u}_{(N)}$ be these estimates in increasing order. We estimate $U_\alpha(\design)$ by Monte Carlo, replacing the expectations in \eqref{e:SQgain} with averages over the $N$ samples. This leads to three constructions of the estimator: maximizing the sample average over $\gamma$~\cite{Rockafellar2000}, inserting a sample quantile for $\gamma$, and averaging the smallest information gains. They return the same value. This equivalence is known for the CVaR of a sample~\cite{Hong2014}, and we state it here for the information gain.

\begin{proposition}[Equivalent forms of the estimator]\label{p:equiv_of_estimators}
Let $0\leq\alpha<1$ and $m=\lceil N(1-\alpha)\rceil$. For any $N$ estimated information gains, the following three forms of the estimator are equal:
\begin{equation} \label{e:equiv_estimators}
\begin{aligned}
    \widehat{U}_\alpha(\design) &= \max_{\gamma\in\RR}\left\{\gamma-\frac{1}{N(1-\alpha)} \sum_{i=1}^N\max\{0,\gamma-\uposthat(\design,y^{(i)})\}\right\} && \text{(variational)} \\
    &= \hat{u}_{(m)}-\frac{1}{N(1-\alpha)} \sum_{i=1}^N\max\{0,\hat{u}_{(m)}-\uposthat(\design,y^{(i)})\} && \text{(quantile)} \\
    &= \frac{1}{N(1-\alpha)}\left[\sum_{i=1}^{m-1}\hat{u}_{(i)}+ \bigl(N(1-\alpha)-m+1\bigr)\hat{u}_{(m)}\right]. && \text{(ordered)}
\end{aligned}
\end{equation}
\end{proposition}
\begin{proof}
Let $X$ take each value $\uposthat(\design,y^{(i)})$ with probability $1/N$, so that expectations over $X$ are averages over the samples. The first two expressions are the variational and quantile forms of $-\CVaR_\alpha(-X)$ in \eqref{e:SQgain}, since $\hat{u}_{(m)}$ is the $(1-\alpha)$-quantile of $X$. Hong et~al.~\cite[Equations~(5) and~(6)]{Hong2014} use the same argument for sampled losses. The third expression is the formula of Rockafellar and Uryasev~\cite[Proposition~8]{Rockafellar2002} for the CVaR of a discrete distribution, applied to $-X$.
\end{proof}

\Cref{p:equiv_of_estimators} holds for any $N$ real values, so the same estimator applies to the CVaR of $\uscore$ or $\ulik$ in \cref{s:dro}, or of any other utility.

The ordered form averages the lowest $(1-\alpha)$ fraction of the estimated information gains, with a fractional weight on $\hat{u}_{(m)}$ when $N(1-\alpha)$ is not an integer. For example, $N=10$ and $\alpha=0.75$ give $N(1-\alpha)=2.5$ and $m=3$, and the estimator averages the two smallest values and half of the third. Because the three forms agree, any of them can be used. The ordered form is convenient for evaluating a given design, since sorting the $N$ estimates once gives $\widehat{U}_\alpha(\design)$ at every risk level, without a numerical optimization and with no further model evaluations. The variational form is convenient when $\design$ and $\gamma$ are optimized jointly (\cref{s:optimization}). Whichever form is used, the estimator is fully specified by how the information gains are estimated, which we present next.

\subsection{Estimation of the information gain and sample reuse}\label{s:reuse}
Bayes' rule turns the information gain into an expectation over the prior,
\begin{equation} \label{e:KL_expanded}
    \upost(\design,y) = \int \pdf(\param|y,\design) \log\frac{\pdf(\param|y,\design)}{\pdf(\param)} \dd\param = \int \frac{\pdf(y|\param,\design)}{\pdf(y|\design)} \log\frac{\pdf(y|\param,\design)}{\pdf(y|\design)}\, \pdf(\param) \dd\param,
\end{equation}
and the evidence $\pdf(y|\design) = \int \pdf(y|\param,\design)\pdf(\param)\dd\param$ is also a prior expectation. We estimate both by Monte Carlo. For each of $N$ outer samples $(\param^{(i)},y^{(i)})$ drawn from $\pdf(\param)\pdf(y|\param,\design)$, let
\begin{equation} \label{e:kl_MC}
\begin{aligned}
    \uposthat(\design,y^{(i)}) &= \frac{1}{M}\sum_{j=1}^M \frac{\pdf(y^{(i)}|\param^{(i,j)},\design)}{\hat{\pdf}(y^{(i)}|\design)} \log\frac{\pdf(y^{(i)}|\param^{(i,j)},\design)}{\hat{\pdf}(y^{(i)}|\design)}, \\
    \hat{\pdf}(y^{(i)}|\design) &= \frac{1}{L}\sum_{k=1}^L \pdf(y^{(i)}|\widetilde{\param}^{(i,k)},\design),
\end{aligned}
\end{equation}
where the inner samples $\param^{(i,j)}$ and $\widetilde{\param}^{(i,k)}$ are drawn from the prior. We consider three strategies for choosing the inner samples, summarized in \cref{t:strategies}. They differ in how many model evaluations they reuse. Partial reuse has $L=M$, and full reuse has $L=M=N$. We write $\widehat{U}_\alpha^{\mathrm{ind}}$, $\widehat{U}_\alpha^{\mathrm{part}}$, and $\widehat{U}_\alpha^{\mathrm{full}}$ for the estimator \eqref{e:equiv_estimators} with the information gains from each strategy.

\begin{table}[htbp]
\centering
\caption{Sampling strategies for the inner estimates in \eqref{e:kl_MC}. New samples are independent prior draws for each outcome $y^{(i)}$. The number of model evaluations includes those for the $N$ outer samples.}
\label{t:strategies}
\begin{tabular}{lllll}
\hline
Strategy & Estimator & Samples $\param^{(i,j)}$ & Samples $\widetilde{\param}^{(i,k)}$ & Model evaluations \\
\hline
Independent sampling & $\widehat{U}_\alpha^{\mathrm{ind}}$ & $M$ new & $L$ new & $N(M+L+1)$ \\
Partial reuse & $\widehat{U}_\alpha^{\mathrm{part}}$ & $M$ new & same as $\param^{(i,j)}$ & $N(M+1)$ \\
Full reuse & $\widehat{U}_\alpha^{\mathrm{full}}$ & $N$ outer samples & same as $\param^{(i,j)}$ & $N$ \\
\hline
\end{tabular}
\end{table}

Independent sampling estimates the evidence from separate samples. It is the most expensive strategy, and it can be unstable because the evidence estimate in the denominator can be close to zero (\cref{s:appendix_d}). With partial and full reuse, \eqref{e:kl_MC} is the importance sampling estimate of the KL divergence used by Ryan et~al.~\cite{Ryan2014}, with the prior as the importance distribution. It becomes less accurate when the posterior is much narrower than the prior, because few prior samples then have a significant weight. The likelihood ratios in \eqref{e:kl_MC} average to one over the inner samples. The estimated information gain is then nonnegative and at most the logarithm of the number of inner samples, which limits the information gain that a given sample size can resolve.

Full reuse takes the outer samples $\param^{(1)},\ldots,\param^{(N)}$ as the inner samples for every outcome. The same $N$ model outputs generate the observations and enter all $N^2$ likelihood evaluations. Huan and Marzouk~\cite{Huan2013} used this form of reuse in the NMC estimator of the EIG. It makes the inner estimates dependent across outcomes, and \cref{s:b_v_method} examines the effect on the variance. At the same number of model evaluations, full reuse generally has a lower error than partial reuse in our benchmark (\cref{s:lin_gauss}). It requires more likelihood evaluations, whose cost is negligible when the model is expensive. We therefore use it in \cref{s:num_experiments} unless noted otherwise. \Cref{a:full_reuse} summarizes the resulting estimator.

\begin{algorithm}[htbp]
\caption{CVaR-IG estimator with full reuse}
\label{a:full_reuse}
\begin{algorithmic}[1]
\REQUIRE Design $\design$, number of samples $N$, risk levels $\alpha$
\STATE Draw $\param^{(1)},\ldots,\param^{(N)}$ from the prior and evaluate $G(\param^{(j)},\design)$ for each
\STATE Draw noise samples $\varepsilon^{(i)}$ and set $y^{(i)} = G(\param^{(i)},\design) + \varepsilon^{(i)}$
\STATE Compute $\uposthat(\design,y^{(i)})$ from \eqref{e:kl_MC} with $\param^{(1)},\ldots,\param^{(N)}$ as the inner samples, for each $i$
\STATE Sort the $N$ estimates
\STATE Evaluate $\widehat{U}_\alpha^{\mathrm{full}}(\design)$ from the ordered form in \eqref{e:equiv_estimators} at each risk level
\end{algorithmic}
\end{algorithm}

\subsection{Properties of the estimators}\label{s:b_v_method}
The estimator $\widehat{U}_\alpha(\design)$ has two sources of error, the finite number of outcomes and the inner estimates of their information gains. We bound its bias from below and its variance from above. The bounds hold for each strategy in \cref{s:reuse}, unless stated otherwise.

\begin{lemma}[Bias of $\widehat{U}_\alpha(\design)$]\label{l:bias}
Let $0<\alpha<1$ and let $\uposthat$ be any of the three estimators in \cref{s:reuse}. Suppose $Y^{(i)}$ has density $\pdf(y|\design)$ and the pairs $(Y^{(i)},\uposthat(\design,Y^{(i)}))$ are identically distributed. Let $(Y,\uposthat(\design,Y))$ denote a pair with their common distribution. Assume the information gain is integrable, and let $\gamma^* = Q_{1-\alpha}\bigl(\upost(\design,Y)\bigr)$. Then
\begin{equation} \label{e:bias_bound}
    \EE[\widehat{U}_\alpha(\design)] - U_\alpha(\design) \geq \frac{1}{1-\alpha}\,\EE\bigl[\min\{\uposthat(\design,Y),\gamma^*\}-\min\{\upost(\design,Y),\gamma^*\}\bigr].
\end{equation}
\end{lemma}
See \hyperref[proof:bias]{Appendix~\ref*{s:proofs_numerical}} for the proof.

\Cref{l:bias} limits how far $\widehat{U}_\alpha(\design)$ can fall below $U_\alpha(\design)$ on average. The lemma also holds with exact information gains. The right-hand side of \eqref{e:bias_bound} is then zero, so the bias is nonnegative, and it vanishes as $N$ increases. Any downward bias therefore comes from the inner estimates. Their errors contribute only when the exact or the estimated information gain is below $\gamma^*$, the threshold of the lower tail, and overestimates offset underestimates. The bias is also at least $-\EE[|\uposthat(\design,Y)-\upost(\design,Y)|]/(1-\alpha)$, which involves only the mean absolute error of the inner estimates. At $\alpha=0$, the bias equals the mean error $\EE[\uposthat(\design,Y)-\upost(\design,Y)]$.

\begin{lemma}[Variance of $\widehat{U}_\alpha(\design)$]\label{l:variance}
Let $0\leq \alpha<1$ and let $\uposthat$ be any of the three estimators in \cref{s:reuse}. Suppose the outcomes $Y^{(i)}$, $i=1,\ldots,N$, are independent with density $\pdf(y|\design)$ and the pairs $(Y^{(i)},\uposthat(\design,Y^{(i)}))$ are identically distributed. Let $(Y,\uposthat(\design,Y))$ denote a pair with their common distribution. Assume the information gain and its estimate have finite second moments. Then
\begin{equation} \label{e:var_bound}
    \Var(\widehat{U}_\alpha(\design)) \leq \frac{1}{1-\alpha}\left(\sqrt{\frac{\Var(\upost(\design,Y))}{N(1-\alpha)}} + \sqrt{\Var\bigl(\uposthat(\design,Y)-\upost(\design,Y)\bigr)}\right)^{\!2}.
\end{equation}
If the estimates $\uposthat(\design,Y^{(i)})$ are also independent, as with independent sampling and partial reuse, then
\begin{equation} \label{e:var_bound_ind}
    \Var(\widehat{U}_\alpha(\design)) \leq \frac{\Var(\uposthat(\design,Y))}{N(1-\alpha)^2}.
\end{equation}
\end{lemma}
See \hyperref[proof:variance]{Appendix~\ref*{s:proofs_numerical}} for the proof. It uses the Efron--Stein inequality, which Levy et~al.~\cite{Levy2020} apply to gradient estimates of the CVaR.

With partial and full reuse, the estimates lie between zero and the logarithm of the number of inner samples, so their second moments are finite. With independent sampling, they can be infinite (\cref{s:appendix_d}).

The two terms in \eqref{e:var_bound} correspond to the two sources of error. The first comes from the $N$ outcomes. The second is the variability of the inner estimates, which typically decreases as $1/\sqrt{M}$ for $M$ inner samples. With full reuse, $M=N$, so both terms decrease as $1/\sqrt{N}$ and the bound on the variance decreases as $1/N$. When the estimates are independent across outcomes, the inner errors also average out over the $N$ outcomes, which gives \eqref{e:var_bound_ind}.

The bounds are conservative, and their purpose is to show the dependence on the sample sizes and the risk level. Both variance bounds increase with $\alpha$ because the estimator averages fewer outcomes. The variance itself can increase or decrease with $\alpha$, depending on the sampling strategy and the distribution of the information gain. We examine these effects numerically in \cref{s:lin_gauss,s:appendix_d}.

\subsection{Comparison with nested Monte Carlo}\label{s:eig_comparison}
At $\alpha=0$, the CVaR-IG equals the EIG, and the ordered form in \cref{p:equiv_of_estimators} reduces to the sample mean of the estimated information gains. Thus $\widehat{U}_0$ is also an estimator of the EIG, and Ryan et~al.~\cite{Ryan2014} use an average of the same form. We compare it with the common NMC estimator of Ryan~\cite{Ryan2003}, which is built on the log-ratio form in the second line of \eqref{e:EIG},
\begin{equation} \label{e:NMC_EIG}
    \widehat{U}^{\mathrm{NMC}}(\design) = \frac{1}{N}\sum_{i = 1}^N \log \frac{\pdf(y^{(i)}|\param^{(i)}, \design)}{\hat{\pdf}(y^{(i)}|\design)},
\end{equation}
where $\hat{\pdf}(y^{(i)}|\design)$ is the evidence estimate in \eqref{e:kl_MC}. Its inner samples can be new for each outcome~\cite{Ryan2003}, or they can be the outer samples $\param^{(1)},\ldots,\param^{(N)}$ with full reuse~\cite{Huan2013}.

\begin{proposition}[Comparison with NMC at $\alpha=0$]\label{p:eigvar}
Let $(\Param^{(i)},Y^{(i)})$, $i=1,\ldots,N$, be independent samples from $\pdf(\param,y|\design)$, and assume $\EE[(\uscore)^2]<\infty$. With exact evidence and exact information gains, define
\[
    \widehat{U}^{\mathrm{NMC,exact}} = \frac{1}{N}\sum_{i=1}^N \log\frac{\pdf(Y^{(i)}|\Param^{(i)},\design)}{\pdf(Y^{(i)}|\design)} \qquad\text{and}\qquad \widehat{U}_0^{\mathrm{exact}} = \frac{1}{N}\sum_{i=1}^N\upost(\design,Y^{(i)}).
\]
Then
\begin{equation} \label{e:var_gap}
    \Var(\widehat{U}^{\mathrm{NMC,exact}}) = \Var(\widehat{U}_0^{\mathrm{exact}}) + \frac{1}{N}\,\EE\bigl[\Var(\uscore|Y)\bigr].
\end{equation}
If both estimators use full reuse, the evidence estimate $\hat{\pdf}(y|\design)$ is the average of $\pdf(y|\Param^{(j)},\design)$ over $j=1,\ldots,N$. Then for every $N$,
\begin{equation} \label{e:equal_bias}
    \EE[\widehat{U}_0^{\mathrm{full}}] = \EE[\widehat{U}^{\mathrm{NMC}}] = U_0(\design) - \EE\bigl[\DKL(\hat{\pdf}_{Y|\design}\|\pdf_{Y|\design})\bigr],
\end{equation}
where the outer expectation is over the prior samples, and for each $i$,
\begin{equation} \label{e:term_var}
    \Var\bigl(\uposthat(\design,Y^{(i)})\bigr) \leq \Var\left(\log\frac{\pdf(Y^{(i)}|\Param^{(i)},\design)}{\hat{\pdf}(Y^{(i)}|\design)}\right).
\end{equation}
\end{proposition}

See \hyperref[proof:eigvar]{Appendix~\ref*{s:proofs_numerical}} for the proof.

The identity \eqref{e:var_gap} compares the two estimators without inner sampling error. The variance of NMC is larger because the log-ratio varies with $\Param$ at a fixed outcome, and $\upost$ averages over this variation.

The other two results apply to full reuse, where both estimators use the same samples and the same model evaluations. By \eqref{e:equal_bias}, their biases are equal at every $N$, so a lower variance also means a lower mean-square error. The bias is never positive, since the KL divergence is nonnegative. This is the known lower bound on the EIG for NMC with full reuse~\cite{Poole2019,Huan2024}. By \eqref{e:term_var}, each term averaged by $\widehat{U}_0^{\mathrm{full}}$ has a variance no larger than that of the corresponding NMC term. The terms are correlated through the shared prior samples, so the variance of their average is not guaranteed to be lower. It is lower in all our numerical examples. At the optimal designs in \cref{s:num_experiments}, the variance of $\widehat{U}^{\mathrm{NMC}}$ is between $1.4$ and $36$ times that of $\widehat{U}_0$.

The lower variance of $\widehat{U}_0$ may seem surprising, since NMC is designed for the EIG. For each outcome, NMC evaluates the log-ratio only at the parameter that generated it, and uses the likelihoods of the other samples only to estimate the evidence. In contrast, $\widehat{U}_0$ averages the log-ratio over the posterior, with the same likelihoods as weights. This is a form of Rao--Blackwellization that conditions on $Y$ and, with full reuse, on the set of prior samples. Dinkel et~al.~\cite{Dinkel2026} condition on $\Param$ instead, by averaging over additional noise samples at each parameter.

\subsection{Optimization over designs}\label{s:optimization}
The estimator can be combined with the optimization methods used for the EIG~\cite[Section~4.3]{Huan2024}. In one or two dimensions, a grid search is sufficient and also shows how $\widehat{U}_\alpha$ varies with the design. The same model evaluations give $\widehat{U}_\alpha$ at every risk level, so one grid search provides the optimal designs for all of them. We use the same prior and noise samples at every design, which reduces the error in comparisons between designs, especially nearby ones. With more design variables, derivative-free methods such as Bayesian optimization require only values of $\widehat{U}_\alpha(\design)$ at selected designs. We compare Bayesian optimization with a grid search in \cref{s:sensor}.

When the gradient of $G$ with respect to $\design$ is available, the variational form in \eqref{e:SQgain} leads to the joint problem~\cite{Rockafellar2000}
\begin{equation} \label{e:joint_opt}
    \max_{\design\in\designset,\,\gamma\in\RR} \EE\left[\gamma-\frac{1}{1-\alpha}\max\{0,\gamma-\upost(\design,Y)\}\right],
\end{equation}
whose optimal $\design$ maximizes $U_\alpha$ for $0<\alpha<1$. With $Y = G(\Param,\design)+\noise$, the expectation is over $\Param$ and $\noise$, whose distributions do not depend on $\design$. Stochastic gradient methods, which have been used for the EIG~\cite{Huan2014}, can then update $\design$ and $\gamma$ from a small batch of outcomes at each iteration, without computing a quantile. Only outcomes with an information gain below $\gamma$ contribute to the gradient with respect to $\design$, so a larger $\alpha$ requires a larger batch to keep the same number of contributing outcomes. The information gain and its gradient still require inner estimates, which introduce a bias that decreases with the number of inner samples. All outcomes in a batch can share the same inner samples.

\section{Numerical Results} \label{s:num_experiments}

This section evaluates the CVaR-IG and its estimator on three problems. The linear-Gaussian benchmark in \cref{s:lin_gauss} has a closed-form solution, which we use to assess the accuracy of the estimator. The nonlinear test problem in \cref{s:nonlin_test} has a one-dimensional design space, where we examine how the optimal design changes with the risk level and why. The sensor placement problem in \cref{s:sensor} considers a more realistic setting of contaminant source detection. Unless noted otherwise, $\widehat{U}_\alpha$ is the full-reuse estimator $\widehat{U}_\alpha^{\mathrm{full}}$ of \cref{s:reuse}.

We also compare designs selected with other criteria. Which criterion is appropriate depends on the context and goal of the experiment, and we do not claim that one is better than another. The problem posed in this paper is to maximize the CVaR-IG. We therefore evaluate every design by this objective, whichever criterion selected it, and ask how well each design strategy performs at this task. We measure the performance by the regret,
\begin{equation} \label{e:regret}
    R_\alpha(\design) = U_\alpha(\design_\alpha^*) - U_\alpha(\design),
\end{equation}
which is the CVaR-IG lost by using $\design$ in place of an optimal design $\design_\alpha^*$ from \eqref{e:overall_goal}. The other criteria are the EIG, the mean--variance criterion~\cite{Shen2026} $U_0(\design) - \lambda\Var(\upost(\design,Y))$ with penalty weight $\lambda > 0$, and the CVaR of the posterior standard deviation, which is minimized and follows the deviation-based framework of Jakeman et~al.~\cite{Jakeman2026}. Finally, we examine the robustness interpretation of \cref{s:properties} by computing the mean information gain of the designs under misspecified priors.

\subsection{Linear-Gaussian benchmark} \label{s:lin_gauss}
Consider the linear model $G(\Param,\design) = \design\Param$ with prior $\Param \sim \Normal(0, \sigma^2_{\mathrm{pr}})$ and noise $\noise \sim \Normal(0, \sigma^2_{\epsilon})$. The CVaR-IG has the closed form
\begin{equation} \label{e:sq_analytical}
    U_\alpha(\design) = -\frac{1}{2}\log\bigl(1-r(\design)\bigr) - \frac{\tau_\alpha}{2}\,r(\design), \qquad r(\design) = \frac{\design^2\sigma^2_{\mathrm{pr}}}{\design^2\sigma^2_{\mathrm{pr}} + \sigma^2_{\epsilon}},
\end{equation}
where $r(\design)$ is the fraction of $\Var(Y)$ contributed by the signal $\design\Param$, and the rest by the noise. See \cref{s:appendix_a} for a derivation. The first term of $U_\alpha$ above is the EIG, and the second is the reduction due to risk aversion. The factor $\tau_\alpha = \sqrt{2/\pi}\,z_\alpha e^{-z_\alpha^2/2}/(1-\alpha)$, with $z_\alpha$ the $(1-\alpha/2)$ quantile of the standard normal distribution, increases from 0 at $\alpha = 0$ toward 1 as $\alpha \to 1$.

We set $\sigma^2_{\mathrm{pr}} = 2$ and $\designset = [0,3]$, and consider the noise variances $\sigma^2_{\epsilon} = 0.5$ and $10^{-4}$. Since $\tau_\alpha < 1$, $U_\alpha$ increases with $r$ and thus with $\design$. The optimal design is $\design_\alpha^* = 3$ at every risk level.

\begin{figure}[htbp]
    \centering
    \includegraphics[width=\textwidth]{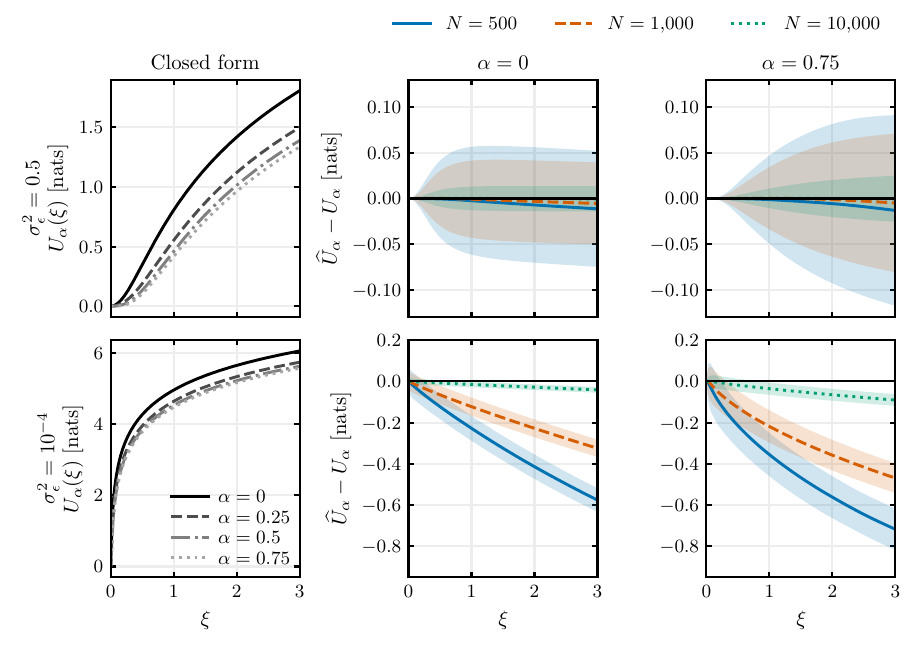}
    \caption{Linear-Gaussian benchmark. Closed form of $U_\alpha(\design)$ (left), and error of the full-reuse estimator $\widehat{U}_\alpha(\design)$ at $\alpha = 0$ (middle) and $\alpha = 0.75$ (right) for different sample sizes $N$. Lines are the mean error over 1000 trials at 101 evenly spaced designs, and shaded regions are $\pm 2$ standard deviations. The estimator is nearly unbiased at the larger noise variance (top). It is biased low at the smaller noise variance (bottom), and the bias shrinks as $N$ increases.}
    \label{f:benchmark_error}
\end{figure}

\paragraph{Accuracy of the estimator}
\Cref{f:benchmark_error} shows the closed form \eqref{e:sq_analytical} and the error of the full-reuse estimator $\widehat{U}_\alpha$ over 1000 trials. At $\sigma^2_{\epsilon} = 0.5$, the bias is below $0.02$ nats in magnitude for all designs and sample sizes shown. At $\sigma^2_{\epsilon} = 10^{-4}$, the estimator underestimates the CVaR-IG, and the bias shrinks as $N$ increases. For $\alpha = 0.75$ and $\design = 3$, the bias is about $-0.7$ nats at $N = 500$ and less than $0.1$ nats in magnitude at $N = 10{,}000$. The posterior standard deviation at this design is only about $0.2\%$ of the prior standard deviation, so very few of the prior samples contribute to each inner estimate, hence the larger bias. The spread of the estimates decreases approximately as $1/\sqrt{N}$ and is larger at $\alpha = 0.75$ than at $\alpha = 0$. At $\design = 0$, the data carry no information about $\Param$ and every estimate is exactly zero.

\paragraph{Effect of sample reuse}
The increase of the variance with $\alpha$ comes from sample reuse. With exact values of $\upost$, the variance would decrease with $\alpha$ in this benchmark. The information gain has a minimum at $y = 0$, and many outcomes lie close to it. A larger $\alpha$ averages fewer outcomes, and their information gains are much closer together. At $\alpha = 0.75$ and $\design = 3$, they all lie within about $0.05$ nats of the minimum. The full-reuse estimator uses the same $N$ prior samples in every inner estimate. The outcomes in the lower tail all have $y$ near zero, so their estimates rely mainly on the prior samples with $\param$ near zero. When a trial happens to draw too many of these samples, the evidence is overestimated and the information gain is underestimated for all of these outcomes at once, and averaging over them does not reduce the error. The effect grows with $\alpha$ because the lower tail moves closer to $y = 0$. Its estimates then rely on fewer prior samples near $\param = 0$, and this number varies more relative to its mean.
\Cref{s:appendix_d} shows that the full-reuse variance at $\alpha = 0.75$ is more than two orders of magnitude larger than the variance with exact values.

\begin{figure}[htbp]
    \centering
    \includegraphics[width=\textwidth]{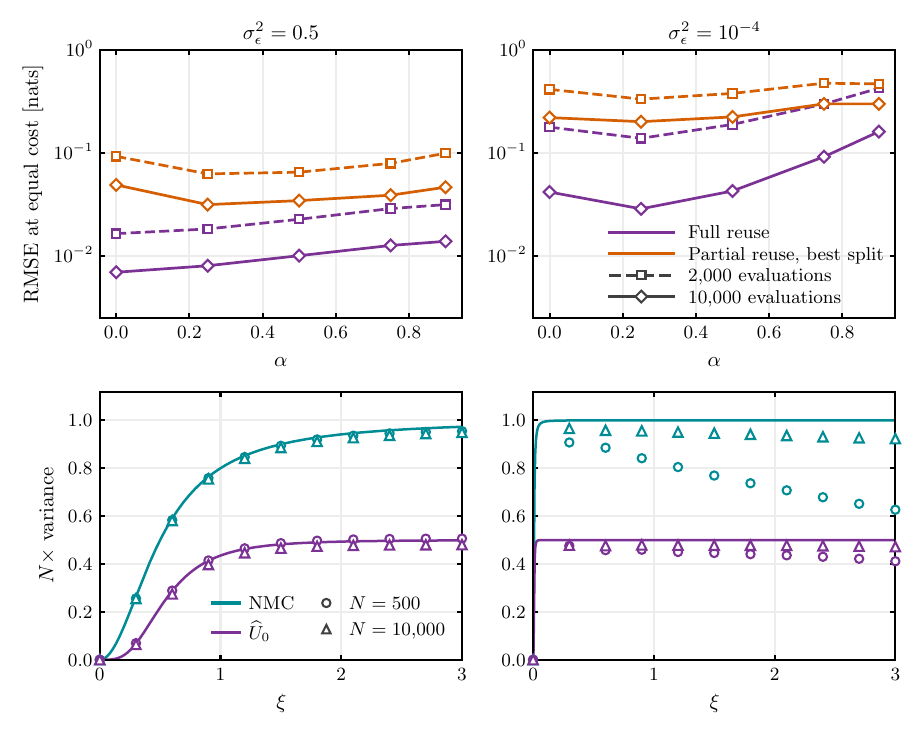}
    \caption{Cost and variance of the estimators for the linear-Gaussian benchmark. Top: RMSE of $\widehat{U}_\alpha(3)$ with full reuse and partial reuse for the same number of model evaluations. Bottom: variance of $\widehat{U}_0(\design)$ and $\widehat{U}^{\mathrm{NMC}}(\design)$, multiplied by $N$. Lines are the leading-order formulas \eqref{e:var_ratio}, and markers are the variances of the simulated estimates over 1000 trials, shown at every tenth design. Full reuse has the lower error at equal cost in all but one case, and $\widehat{U}_0$ has the lower variance of the two EIG estimators.}
    \label{f:benchmark_variance}
\end{figure}

The partial-reuse estimator $\widehat{U}_\alpha^{\mathrm{part}}$ avoids this shared error by drawing $M$ new prior samples for each inner estimate, which requires $N(M+1)$ model evaluations compared with $N$ for full reuse. The top row of \cref{f:benchmark_variance} compares the root-mean-square error (RMSE) of the two estimators at equal cost. For partial reuse, we report the smallest error among several choices of $N$ and $M$ at each $\alpha$. Full reuse has the smaller error by a factor of up to $7$, except at $\alpha = 0.9$, $\sigma^2_{\epsilon} = 10^{-4}$, and $2{,}000$ evaluations, where bias dominates its error and the two are about equal.

\paragraph{Comparison with nested Monte Carlo}
At $\alpha = 0$, the CVaR-IG equals the EIG, and $\widehat{U}_0$ is an alternative to the nested Monte Carlo (NMC) estimator $\widehat{U}^{\mathrm{NMC}}$ in \eqref{e:NMC_EIG}. We compute both estimators from the same $N$ samples with full reuse, so both use the same $N$ model evaluations, and the outer samples also serve as the inner samples in \eqref{e:NMC_EIG}. Their means are equal by \cref{p:eigvar}, and the bottom row of \cref{f:benchmark_variance} shows that $\widehat{U}_0$ has the lower variance. This is because $\widehat{U}_0$ averages estimates of $\upost$, while the NMC estimator averages estimates of the log-ratio $\uscore$, which also varies with $\Param$ at a fixed $Y$. In this benchmark, the leading-order variances are
\begin{equation} \label{e:var_ratio}
    \Var\bigl(\widehat{U}_0(\design)\bigr) \approx \frac{r^2(\design)\,\bigl(2-r^2(\design)\bigr)}{2N}, \qquad \Var\bigl(\widehat{U}^{\mathrm{NMC}}(\design)\bigr) \approx \frac{r(\design)}{N},
\end{equation}
as derived in \cref{s:appendix_a}. The second is at least $1.8$ times the first for every design, and about twice the first when $r(\design)$ is close to 1. The simulations agree with \eqref{e:var_ratio} at $\sigma^2_{\epsilon} = 0.5$. At $\sigma^2_{\epsilon} = 10^{-4}$ and small $N$, both variances are lower than \eqref{e:var_ratio}, and the ratio at $\design = 3$ and $N = 500$ is about $1.5$.

\paragraph{Designs from other criteria}
The EIG is also maximized at $\design = 3$. The posterior variance $(1-r(\design))\,\sigma^2_{\mathrm{pr}}$ is independent of $y$ and decreases with $\design$, so the CVaR of the posterior standard deviation selects $\design = 3$ as well. Both criteria therefore have zero regret. The regret of the mean--variance criterion depends on $\lambda$. The variance of the information gain, $\Var(\upost(\design,Y)) = r^2(\design)/2$, increases with $\design$, so a large penalty weight favors a small $\design$, where the data carry little information about $\Param$. For $\sigma^2_{\epsilon} = 0.5$, the criterion selects $\design = 3$ up to $\lambda \approx 3.7$. At $\lambda = 4$, it selects $\design \approx 0.21$, and its regret $R_{0.75}$ is $1.33$ nats out of $U_{0.75}(3) = 1.34$ nats. For $\sigma^2_{\epsilon} = 10^{-4}$, a similar change occurs at $\lambda \approx 12$. The range of $\lambda$ with zero regret thus depends on the problem.

\subsection{Nonlinear test problem} \label{s:nonlin_test}
We next consider the nonlinear model from Huan and Marzouk~\cite{Huan2013},
\begin{equation} \label{e:nonlin_model}
    G(\Param,\design) = \Param^3\design^2 + \Param\exp(-|0.2-\design|),
\end{equation}
with a uniform prior on $[0,1]$, noise $\noise \sim \Normal(0, 10^{-4})$, and design space $\designset = [0,1]$. We compute $\widehat{U}_\alpha$ with $N = 10{,}000$ on a grid of 101 evenly spaced designs. Since $\Param$ and $Y$ are scalars, we also compute $U_\alpha$ by quadrature, using the midpoint rule on fine uniform grids of $\param$ and $y$, and use these reference values to report the regrets.

\begin{figure}[htbp]
    \centering
    \includegraphics[width=\textwidth]{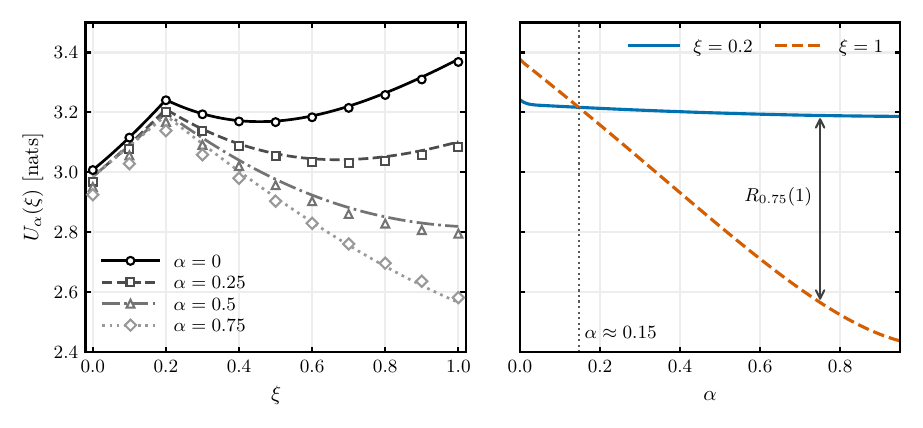}
    \caption{CVaR-IG for the nonlinear test problem. Left: $U_\alpha(\design)$ at four risk levels. Lines are reference values from quadrature, and markers are estimates $\widehat{U}_\alpha(\design)$ with $N = 10{,}000$, shown at every tenth design. Right: reference values of $U_\alpha$ against $\alpha$ for the two designs that maximize it. The optimal design changes from $\design = 1$ to $\design = 0.2$ at $\alpha \approx 0.15$, and the regret of $\design = 1$ grows with $\alpha$ beyond this point.}
    \label{f:nonlin_designs}
\end{figure}

\paragraph{Optimal design and risk level}
\Cref{f:nonlin_designs} (left) shows $U_\alpha(\design)$ for several risk levels. The EIG has local maxima at $\design = 0.2$ and $\design = 1$, and the second is the global maximum. As $\alpha$ increases, $U_\alpha(1)$ decreases much faster than $U_\alpha(0.2)$, and the optimal design changes from $\design = 1$ to $\design = 0.2$ at $\alpha \approx 0.15$ (right). These two designs are the only optimal designs for $\alpha \leq 0.95$. Once $\alpha$ exceeds about $0.5$, the EIG-optimal design has the lowest CVaR-IG of all designs. The estimates are slightly lower than the reference values obtained using quadrature, by less than $0.05$ nats on average for $\alpha \leq 0.75$. In 20 independent runs, the estimated optimal design changes at values of $\alpha$ between $0.13$ and $0.16$.

\begin{figure}[htbp]
    \centering
    \includegraphics[width=\textwidth]{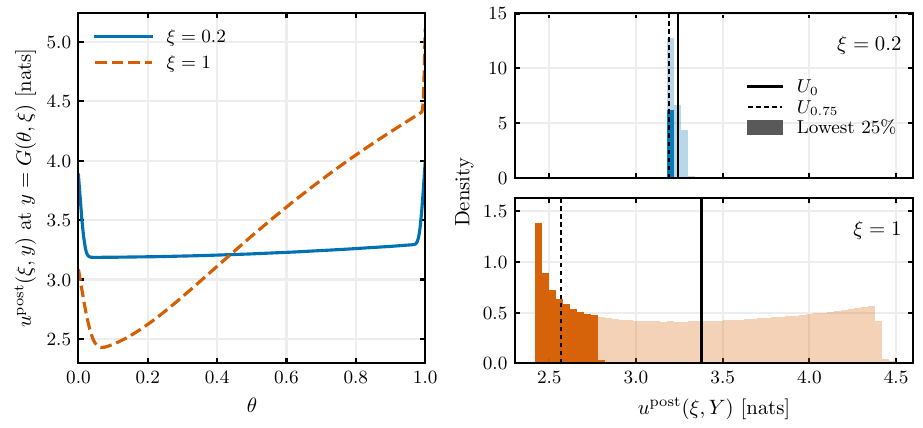}
    \caption{Information gain at the two competing designs of the nonlinear test problem, computed by quadrature. Left: information gain from the noise-free outcome $y = G(\param,\design)$ as a function of $\param$. Right: distribution of $\upost(\design,Y)$, with the lowest $25\%$ of outcomes in the darker color. The design $\design = 1$ has the higher mean $U_0$, and $\design = 0.2$ has the higher lower-tail mean $U_{0.75}$.}
    \label{f:nonlin_gains}
\end{figure}

\paragraph{Cause of the change}
Huan and Marzouk~\cite{Huan2013} compared these two designs through the slope of $G$ with respect to $\param$, since a steeper model output makes the data more informative about $\Param$. The slope is larger at $\design = 0.2$ for $\param < 0.44$ and at $\design = 1$ for $\param > 0.44$, and they found that restricting the prior to either interval makes the corresponding design optimal for the EIG. The same argument explains the effect of the risk level. When the noise is small, the posterior is approximately Gaussian with standard deviation $\sigma_{\epsilon}/|\partial G/\partial\param|$, and the information gain is
\begin{equation} \label{e:nonlin_slope}
    \upost(\design,y) \approx \log\left|\frac{\partial G}{\partial\param}(\param,\design)\right| - \log\bigl(\sigma_{\epsilon}\sqrt{2\pi e}\bigr), \qquad y = G(\param,\design),
\end{equation}
except for $\param$ near 0 or 1, where the bounds of the prior truncate the posterior and increase the information gain. At $\design = 0.2$, the slope stays between $1$ and $1.12$, and all outcomes are about equally informative. At $\design = 1$, the slope increases from $0.45$ to $3.45$ as $\param$ increases from 0 to 1. This design is very informative when $\Param$ is large, which gives it the higher EIG, and much less informative when $\Param$ is small (\cref{f:nonlin_gains}, left). The outcomes from small values of $\Param$ form the lower tail of the information gain, and $U_\alpha$ averages only over this tail (right). Using \eqref{e:nonlin_slope} in place of the exact information gain predicts the change of the optimal design at $\alpha \approx 0.13$.

\paragraph{Designs from other criteria}
The EIG selects $\design = 1$. Its regret is $0.11$ nats at $\alpha = 0.25$ and $0.62$ nats at $\alpha = 0.75$, which are $3\%$ and $20\%$ of the maximum CVaR-IG. Conversely, using $\design = 0.2$ in place of $\design = 1$ lowers the EIG by $0.14$ nats, or $4\%$. The mean--variance criterion selects $\design = 1$ for $\lambda$ below about $0.35$, with the same regret as the EIG, and $\design = 0.2$ for $\lambda$ from $0.35$ to $100$, with zero regret at both risk levels. The CVaR of the posterior standard deviation also selects $\design = 0.2$ at both risk levels.

\paragraph{Misspecified prior}
We now test the robustness interpretation of \cref{s:properties}. The designs $\design = 0.2$ and $\design = 1$ stay fixed, and the experimenter computes the posterior and the information gain with the nominal prior. The parameter that generates the data is drawn from an alternative prior, which is uniform on an interval of width $0.25$. Its density is at most $4 = 1/(1-0.75)$ times the nominal density, so the mean information gain of a design is at least $U_{0.75}(\design)$ for every such interval.

\begin{figure}[htbp]
    \centering
    \includegraphics[width=0.68\textwidth]{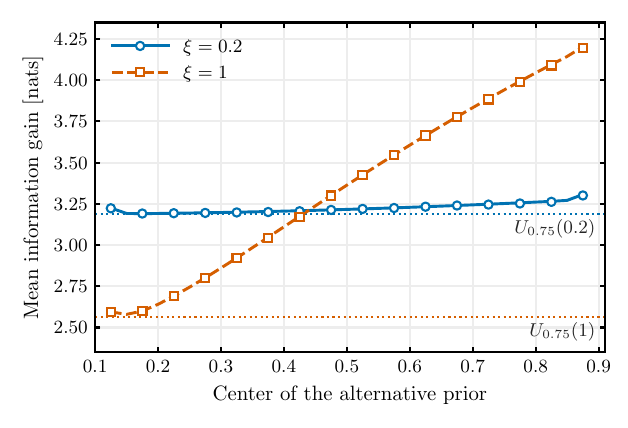}
    \caption{Mean information gain for the nonlinear test problem when the data come from an alternative prior, uniform on an interval of width $0.25$. Lines are reference values from quadrature, and markers are means over 100 trials with $N = 10{,}000$, shown for every other interval. Dotted lines are the lower bounds $U_{0.75}(\design)$. The design $\design = 0.2$ maximizes $U_{0.75}$ and has the higher lowest value.}
    \label{f:misspecified_prior}
\end{figure}

\Cref{f:misspecified_prior} shows the mean information gain against the center of the interval. It stays between $3.19$ and $3.31$ nats at $\design = 0.2$ and ranges from $2.58$ to $4.20$ nats at $\design = 1$. For both designs, the lowest value is within $0.02$ nats of the bound $U_{0.75}(\design)$. The better design changes at a center of about $0.44$, where the slopes of $G$ at the two designs are equal. The design $\design = 0.2$ gives more information when the alternative prior favors smaller values of $\param$, and $\design = 1$ gives more when it favors larger values. Averaged over the intervals shown, the mean information gain is $3.22$ nats at $\design = 0.2$ and $3.36$ nats at $\design = 1$. The CVaR-IG-optimal design thus protects against the least favorable priors at the cost of a lower gain under the more favorable ones.

\paragraph{Comparison with nested Monte Carlo}
The variance reduction of $\widehat{U}_0$ relative to NMC is larger here than at the optimal design of the linear-Gaussian benchmark. Over 1000 trials with full reuse and $N = 10{,}000$, the variance of $\widehat{U}^{\mathrm{NMC}}$ is $2.3$ times that of $\widehat{U}_0$ at $\design = 1$ and $36$ times at $\design = 0.2$. At $\design = 0.2$, $\upost$ is nearly the same for all outcomes, while the log-ratio $\uscore$ averaged by NMC still varies with $\Param$ at a fixed $Y$.

\subsection{Sensor placement problem} \label{s:sensor}
We now place a sensor to locate the source of a contaminant in a domain with buildings, following a problem from Shen and Huan~\cite{Shen2026}. A source at $\param \in [0,1]^2$ produces the concentration $C(z,t;\param)$ at location $z \in [0,1]^2$ and time $t$, which satisfies
\begin{equation} \label{e:diffusion}
    \frac{\partial C(z,t;\param)}{\partial t} = \nabla^2 C(z,t;\param) + \frac{2}{2\pi(0.05)^2}\exp\left(-\frac{\|z-\param\|^2}{2(0.05)^2}\right),
\end{equation}
with $C(z,0;\param) = 0$ and no flux through the domain boundary or the walls of any buildings. A single sensor at $\design$ measures the concentration at $t = 0.16$, so $G(\Param,\design) = C(\design,0.16;\Param)$, with noise $\noise \sim \Normal(0,10^{-4})$. The source and the sensor are both outside the buildings. The prior is uniform over this region, which is also the design space $\designset$. We consider the domain without buildings and eight layouts, called Buildings 1 to 8.

We solve \eqref{e:diffusion} with a finite-volume method on a $100 \times 100$ grid. Since the equation is linear and its discretization is symmetric, one solve for each sensor location gives the readings for all source locations (\cref{s:appendix_sensor}). We compute $\widehat{U}_\alpha$ with $N = 10{,}000$ on a grid of sensor locations with spacing $0.01$. The layouts have reflection symmetries, so we evaluate one part of the domain and reflect the result, where applicable. In addition to grid search, we also apply Bayesian optimization with 40 evaluations, which finds sensors whose estimated CVaR-IG is within $0.1\%$ of the best grid value (\cref{s:appendix_sensor}).

\begin{figure}[htbp]
    \centering
    \includegraphics[width=\textwidth]{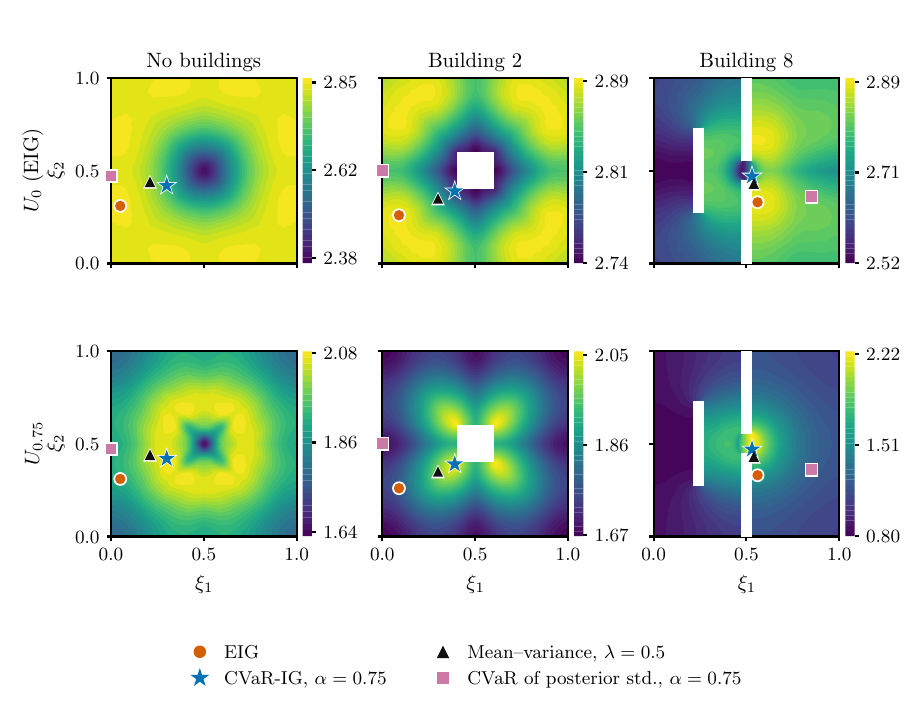}
    \caption{Estimates of the EIG (top) and $U_{0.75}$ (bottom) as functions of the sensor location for three domains, with the optimal sensor of each criterion. White regions are buildings. \Cref{s:appendix_sensor} describes how the sensors are selected. The CVaR-IG-optimal sensor differs from the EIG-optimal sensor in every domain.}
    \label{f:sensor_maps}
\end{figure}

\paragraph{Optimal sensor and risk level}
\Cref{f:sensor_maps} shows the EIG and $U_{0.75}$ for three of the nine domains. We refer to their maximizers as the EIG-optimal and CVaR-IG-optimal sensors. Without buildings, the EIG is largest near the boundary, while $U_{0.75}$ is largest on a ring around the center. For Building 2, $U_{0.75}$ is largest next to the corners of the building, where the EIG is low. In Building 8, a wall with a narrow gap divides the domain. The EIG-optimal sensor lies to one side of the wall, and the CVaR-IG-optimal sensor lies at the gap. \Cref{f:sensor_maps_all} in \cref{s:appendix_sensor} shows the maps for all nine domains and five risk levels.

\begin{figure}[htbp]
    \centering
    \includegraphics[width=\textwidth]{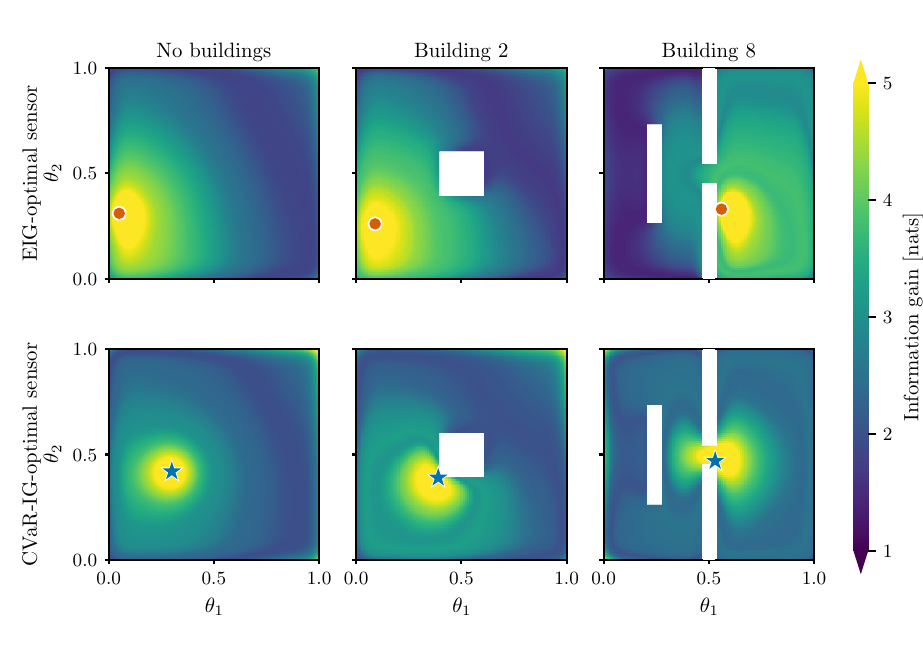}
    \caption{Information gain as a function of the source location for the EIG-optimal sensor (top, circle) and the CVaR-IG-optimal sensor at $\alpha = 0.75$ (bottom, star), evaluated at the noise-free readings. The EIG-optimal sensor gives little information about distant sources and sources behind a building. The CVaR-IG-optimal sensor raises the lowest information gains.}
    \label{f:gain_by_source}
\end{figure}

\paragraph{Cause of the change}
\Cref{f:gain_by_source} shows the information gain for each source location. The EIG-optimal sensor is very informative about nearby sources, which raises its mean information gain, and much less informative about sources that are far away or behind a building. These sources form the lower tail. In Building 8, $23\%$ of the sources give a reading below $0.05$ at this sensor, which is five times the noise standard deviation. At the CVaR-IG-optimal sensor, only $0.1\%$ of the sources do. This sensor is less informative about the sources near the EIG-optimal sensor and more informative about the sources on the other side of the wall. Over the nine domains, the CVaR-IG-optimal sensors have between $0.3\%$ and $6.7\%$ less EIG than the EIG-optimal sensors.

\paragraph{Designs from other criteria}
\Cref{t:sensor_regret} lists the regrets at $\alpha = 0.75$. To avoid evaluating a sensor with the samples that selected it, we select the optimal sensors using 10 sample sets and compute the regrets from 20 others. The EIG-optimal sensors have regrets between $7\%$ and $30\%$ of the maximum CVaR-IG. For Building 7, the EIG of the two optimal sensors differs by only $0.3\%$, while the regret of the EIG-optimal sensor is $22\%$. At $\alpha = 0.25$, the regrets of the EIG-optimal sensors are between $2\%$ and $4\%$ (\cref{t:sensor_regret_25}).

The regret of the mean--variance criterion generally decreases as $\lambda$ increases and is at most $5.6\%$ for $\lambda = 2$ and $5$. In the linear-Gaussian benchmark, however, $\lambda = 4$ leads to the loss of nearly all the CVaR-IG for one of the noise variances, so a value of $\lambda$ that works well in one problem may work poorly in another. For the CVaR of the posterior standard deviation, we use the average standard deviation of the two coordinates of $\Param$. Its regrets are between $6.5\%$ and $44.5\%$. With one sensor, the posterior concentrates along a curve of source locations that give the same reading. The information gain depends on the area covered by the posterior, while the standard deviations depend on the extent of this curve, so the two criteria favor different sensors.

\begin{table}[htbp]
    \centering
    \caption{Regret $R_{0.75}$ of the optimal sensors from other criteria, in percent of the maximum CVaR-IG (last row, in nats). The standard errors are at most $0.4$ percentage points.}
    \label{t:sensor_regret}
    \small
    \begin{tabular}{@{}lrrrrrrrrr@{}}
    \hline
    & No & \multicolumn{8}{c}{Building} \\
    Criterion & buildings & 1 & 2 & 3 & 4 & 5 & 6 & 7 & 8 \\
    \hline
    EIG & 8.2 & 6.9 & 13.9 & 16.1 & 13.3 & 18.7 & 14.2 & 22.4 & 30.2 \\
    Mean--variance, $\lambda = 0.1$ & 7.2 & 3.6 & 11.6 & 10.7 & 9.2 & 18.7 & 14.3 & 3.2 & 22.1 \\
    Mean--variance, $\lambda = 0.5$ & 2.5 & 4.7 & 3.6 & 11.8 & 1.5 & 1.6 & 4.7 & 2.4 & 10.6 \\
    Mean--variance, $\lambda = 2$ & 0.6 & 4.6 & 0.1 & 0.3 & 0.9 & 1.9 & 5.6 & 3.3 & 4.2 \\
    Mean--variance, $\lambda = 5$ & 0.2 & 4.6 & 0.1 & 0.3 & 0.8 & 1.9 & 5.6 & 3.3 & 1.8 \\
    CVaR of posterior std. & 8.5 & 6.5 & 18.4 & 15.8 & 15.4 & 21.2 & 19.2 & 32.3 & 44.5 \\
    \hline
    Maximum $U_{0.75}$ [nats] & 2.05 & 2.31 & 2.05 & 2.13 & 2.01 & 1.95 & 2.09 & 2.10 & 2.23 \\
    \hline
    \end{tabular}
\end{table}

\paragraph{Misspecified prior}
We repeat the robustness test of \cref{s:nonlin_test} with the EIG-optimal sensor and the CVaR-IG-optimal sensor of each domain. Each alternative prior is uniform on the quarter of the region outside the buildings that is closest to a given center in the max-norm. Its density is again at most 4 times the nominal density, so $U_{0.75}(\design)$ is a lower bound on the mean information gain. We use 36 centers on a $6 \times 6$ grid over $[0.25,0.75]^2$.

\begin{figure}[htbp]
    \centering
    \includegraphics[width=\textwidth]{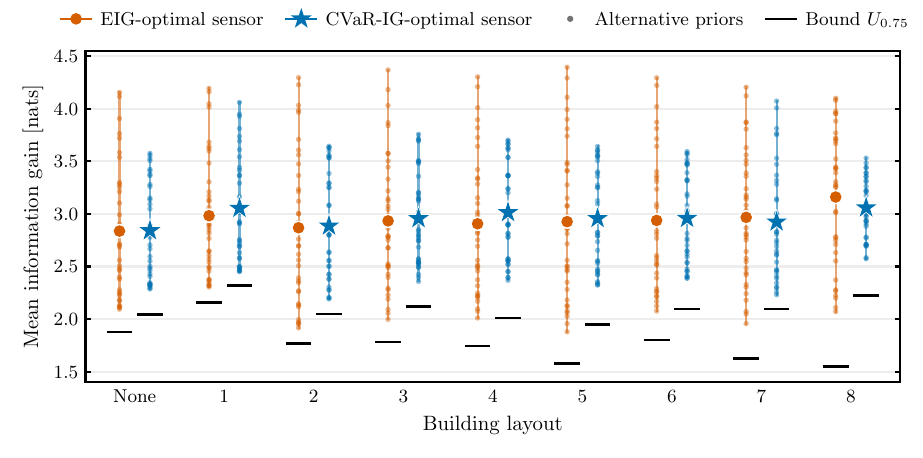}
    \caption{Mean information gain of the EIG-optimal sensor (orange) and the CVaR-IG-optimal sensor at $\alpha = 0.75$ (blue) when the source is drawn from an alternative prior. Small dots are the 36 alternative priors, large markers are their averages, and black lines are the lower bounds $U_{0.75}(\design)$. All values are averages over 20 sample sets with $N = 10{,}000$. The CVaR-IG-optimal sensor has the higher lowest value in every domain.}
    \label{f:sensor_misspecified}
\end{figure}

\Cref{f:sensor_misspecified} shows the mean information gain for each alternative prior. In every domain, the lowest value is higher for the CVaR-IG-optimal sensor, by $0.15$ to $0.50$ nats. The difference is largest in Building 8, where the least favorable prior for the EIG-optimal sensor places the sources on the other side of the wall. The EIG-optimal sensor has the higher maximum in every domain, for alternative priors centered near the sensor, and gives more information for between 7 and 20 of the 36 priors. The averages over the 36 priors differ by at most $0.11$ nats, and neither sensor has the higher average in all domains.

\paragraph{Accuracy and comparison with nested Monte Carlo}
We check the estimator at the EIG-optimal and CVaR-IG-optimal sensors of the nine domains. At each sensor, the average of $\widehat{U}_{0.75}$ over 20 sample sets is within $0.012$ nats of a reference value obtained using $200{,}000$ samples. As in the previous examples, $\widehat{U}_0$ has a lower variance than NMC. Over 300 sample sets with full reuse and $N = 10{,}000$, the variance of $\widehat{U}^{\mathrm{NMC}}$ is between $1.4$ and $2.1$ times that of $\widehat{U}_0$ at these sensors.

\section{Conclusions} \label{s:conclusions}
Bayesian OED conventionally ranks designs by the expectation of a utility over all possible outcomes, while an experiment realizes only one of them. A design with a high EIG can therefore carry a sizable chance of an uninformative experiment. To account for this risk, we proposed the CVaR-IG, which averages the information gain over the least informative $1-\alpha$ fraction of outcomes. The risk level $\alpha$ moves the criterion from the EIG at $\alpha=0$ toward the worst-case information gain as $\alpha\to1$. The CVaR-IG is also the smallest mean information gain over all models obtained by reweighting the prior and the likelihood within a bound set by $\alpha$, which makes it robust to misspecification of the data-generating model. Applying CVaR to the other random variables whose mean is the EIG leads to different criteria that also penalize errors of the posterior.

We developed a nested Monte Carlo estimator that reuses one set of model evaluations for all inner estimates and all risk levels, and we bounded its bias from below and its variance from above. At $\alpha=0$, it has the same bias as the standard nested Monte Carlo estimator of the EIG with the same model evaluations, and a lower variance in all our examples. It is therefore also useful for risk-neutral design.

We demonstrated the criterion and the estimator on a linear-Gaussian benchmark, a nonlinear test problem, and a sensor placement problem for contaminant source detection in domains with buildings. In the benchmark, the error of the estimator decreases with the sample size, and the same design is optimal at every risk level. In the other two problems, the optimal design changes with $\alpha$. For sensor placement, the EIG-optimal sensors lose between $7\%$ and $30\%$ of the maximum CVaR-IG at $\alpha=0.75$, since they gain little information about sources that are far away or behind a building. Under misspecified priors, the lowest mean information gain is higher for the CVaR-IG-optimal sensor in every domain.

Our approach has several limitations that suggest directions for future work. First, the risk level $\alpha$ is left to the experimenter. With a grid search, the optimal designs for all risk levels come from the same model evaluations and can be compared before $\alpha$ is chosen, but guidance that relates $\alpha$ to the consequences of an uninformative experiment would be valuable. Second, the full-reuse estimator is biased when the posterior is much narrower than the prior, since few prior samples then contribute to each inner estimate. Importance distributions adapted to each outcome could reduce this bias, at the cost of more model evaluations. Third, our examples have at most two parameters and two design variables, and higher dimensions are more challenging in both spaces. In a higher-dimensional parameter space, the posterior often covers a smaller fraction of the prior, which makes the inner estimates less accurate. Posterior approximations and dimension reduction could help. In a higher-dimensional design space, a grid search becomes infeasible, and the optimization must be repeated for each risk level. Gradient-based methods built on the variational form of CVaR are a promising direction. Fourth, the perturbed models reweight the prior and the likelihood jointly, which can be conservative when only the prior is uncertain. Restricting the reweighting to the prior would give a less conservative criterion. Finally, the CVaR-IG could be extended to sequential and goal-oriented Bayesian OED, or used as a constraint while maximizing the EIG.

\appendix
\crefalias{section}{appendix}
\section{Closed Form for the Linear-Gaussian Benchmark} \label{s:appendix_a}
We derive the closed form \eqref{e:sq_analytical} of the CVaR-IG and the variances \eqref{e:var_ratio}. The key step is to write the information gain in terms of one standard normal variable.

\paragraph{Information gain}
Let $s^2 = \design^2\sigma^2_{\mathrm{pr}} + \sigma^2_{\epsilon}$ be the variance of $Y$, so that $Z = Y/s$ follows a standard normal distribution. We write $r$ for $r(\design)$ in \eqref{e:sq_analytical}, and so $r = \design^2\sigma^2_{\mathrm{pr}}/s^2$ and $1-r = \sigma^2_{\epsilon}/s^2$. The posterior of $\Param$ is Gaussian with variance and mean
\begin{equation}
    \sigma^2_{\mathrm{post}} = \frac{\sigma^2_{\mathrm{pr}}\,\sigma^2_{\epsilon}}{s^2} = (1-r)\,\sigma^2_{\mathrm{pr}}, \qquad \mu_{\mathrm{post}} = \frac{\design\sigma^2_{\mathrm{pr}}}{s^2}\,Y = \frac{\design\sigma^2_{\mathrm{pr}}}{s}\,Z.
\end{equation}
Therefore $\sigma^2_{\mathrm{post}}/\sigma^2_{\mathrm{pr}} = 1-r$ and $\mu^2_{\mathrm{post}}/\sigma^2_{\mathrm{pr}} = r Z^2$. Substituting these ratios into the scalar form of \eqref{e:ig_lg} gives
\begin{equation} \label{e:ig_scalar}
\begin{aligned}
    \upost(\design,Y) &= \frac{1}{2}\left[\log\frac{\sigma^2_{\mathrm{pr}}}{\sigma^2_{\mathrm{post}}} + \frac{\sigma^2_{\mathrm{post}}}{\sigma^2_{\mathrm{pr}}} - 1 + \frac{\mu^2_{\mathrm{post}}}{\sigma^2_{\mathrm{pr}}}\right]
    = -\frac{1}{2}\log(1-r) + \frac{r}{2}\bigl(Z^2 - 1\bigr).
\end{aligned}
\end{equation}
Since $\EE[Z^2] = 1$, the second term has zero mean and the first term is the EIG.

\paragraph{CVaR-IG}
The CVaR-IG is the mean of \eqref{e:ig_scalar} over the lowest $(1-\alpha)$ fraction of outcomes. The information gain increases with $Z^2$, so these are the outcomes with $|Z| \leq z_\alpha$ for some $z_\alpha$. This interval has probability $1-\alpha$ and leaves $\alpha/2$ in each tail, so $z_\alpha$ is the $(1-\alpha/2)$ quantile of the standard normal distribution.

It remains to find the mean of $Z^2$ over this interval. The standard normal density $\varphi$ satisfies $\varphi'(z) = -z\varphi(z)$, and integration by parts gives
\begin{equation}
    \int_{-z_\alpha}^{z_\alpha} z^2\varphi(z) \dd z = \Bigl[-z\varphi(z)\Bigr]_{-z_\alpha}^{z_\alpha} + \int_{-z_\alpha}^{z_\alpha} \varphi(z) \dd z = -2z_\alpha\varphi(z_\alpha) + (1-\alpha).
\end{equation}
Dividing by the probability $1-\alpha$ of the interval, we obtain
\begin{equation}
    \EE\bigl[Z^2 \,\big|\, |Z| \leq z_\alpha\bigr] = 1 - \frac{2 z_\alpha \varphi(z_\alpha)}{1-\alpha} = 1 - \tau_\alpha.
\end{equation}
Since \eqref{e:ig_scalar} is linear in $Z^2$, its mean over the interval follows by replacing $Z^2$ with $1-\tau_\alpha$,
\begin{equation}
    U_\alpha(\design) = -\frac{1}{2}\log(1-r) + \frac{r}{2}\bigl[(1-\tau_\alpha) - 1\bigr] = -\frac{1}{2}\log(1-r) - \frac{\tau_\alpha}{2}\,r,
\end{equation}
which is \eqref{e:sq_analytical}.

\paragraph{Variances of the estimators}
Since $\Var(Z^2) = 2$, \eqref{e:ig_scalar} gives $\Var(\upost(\design,Y)) = (r/2)^2 \cdot 2 = r^2/2$, which is $N$ times the variance of an average of $N$ exact information gains. With full reuse, each prior sample $\param^{(i)}$ also enters every inner estimate. To leading order in $1/N$, the errors of the estimator are
\begin{equation} \label{e:full_reuse_linear}
    \widehat{U}_0(\design) - U_0(\design) \approx \frac{1}{N}\sum_{i=1}^N \Bigl[\upost(\design,y^{(i)}) - U_0(\design) + \ulik(\design,\param^{(i)}) - \EE\bigl[\upost(\design,Y) \,\big|\, \Param = \param^{(i)}\bigr]\Bigr],
\end{equation}
where the last two terms are the effect of $\param^{(i)}$ on the inner estimates. Let $T = \Param/\sigma_{\mathrm{pr}}$. Up to constants, $\ulik(\design,\Param) = r T^2/2$ and $\EE[\upost(\design,Y)|\Param] = r^2 T^2/2$, so each term of the sum equals $\frac{r}{2}\bigl[Z^2 + (1-r)T^2\bigr]$ plus a constant. Two jointly Gaussian standard normal variables with correlation $c$ satisfy $\Cov(Z^2,T^2) = 2c^2$, and the correlation of $Z$ and $T$ is $\sqrt{r}$. The variance of each term is therefore
\begin{equation}
    \frac{r^2}{4}\bigl[2 + 2(1-r)^2 + 4r(1-r)\bigr] = \frac{r^2(2-r^2)}{2}.
\end{equation}

For the NMC estimator, the inner estimates have no effect at this order, and the leading term is $\Var(\uscore(\design,Y,\Param))/N$. Let $W = \noise/\sigma_{\epsilon}$ be the standardized noise. The data have distribution $\Normal(\design\Param, \sigma^2_{\epsilon})$ given $\Param$ and $\Normal(0, s^2)$ under the evidence, so
\begin{equation}
    \uscore(\design,Y,\Param) = \log\frac{\pdf(Y|\Param,\design)}{\pdf(Y|\design)} = \log\frac{s}{\sigma_{\epsilon}} - \frac{W^2}{2} + \frac{Z^2}{2} = -\frac{1}{2}\log(1-r) + \frac{1}{2}\bigl(Z^2 - W^2\bigr).
\end{equation}
The variables $Z$ and $W$ are correlated because the noise is part of $Y$, and their correlation is $\sigma_{\epsilon}/s = \sqrt{1-r}$. By the same covariance formula, $\Cov(Z^2,W^2) = 2(1-r)$. The variance of the log-ratio is therefore
\begin{equation}
    \Var\bigl(\uscore(\design,Y,\Param)\bigr) = \frac{1}{4}\bigl[\Var(Z^2) + \Var(W^2) - 2\Cov(Z^2,W^2)\bigr] = \frac{1}{4}\bigl[2 + 2 - 4(1-r)\bigr] = r.
\end{equation}

\section{Comparison of the Sampling Strategies} \label{s:appendix_d}

\begin{figure}[htbp]
    \centering
    \includegraphics[width=\textwidth]{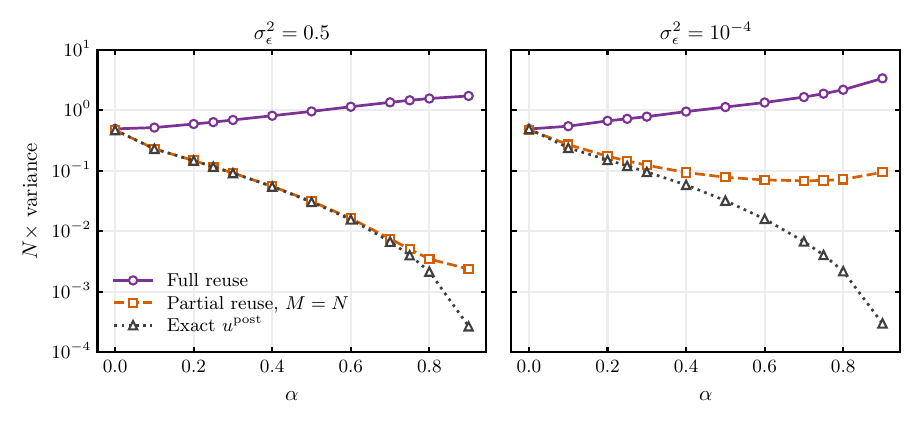}
    \caption{Variances of $\widehat{U}_\alpha^{\mathrm{full}}(3)$, $\widehat{U}_\alpha^{\mathrm{part}}(3)$, and $\widehat{U}_\alpha^{\mathrm{exact}}(3)$ over 500 trials, multiplied by $N$, for the linear-Gaussian benchmark with $N = 10{,}000$. As $\alpha$ increases, the variance increases with full reuse and decreases with exact values of $\upost$.}
    \label{f:variance_alpha}
\end{figure}

This appendix compares the sampling strategies of \cref{s:reuse} on the linear-Gaussian benchmark of \cref{s:lin_gauss} at $\design = 3$. \Cref{f:variance_alpha} shows the variances of the full-reuse estimator $\widehat{U}_\alpha^{\mathrm{full}}$, the partial-reuse estimator $\widehat{U}_\alpha^{\mathrm{part}}$ with $M = N$, and the estimator $\widehat{U}_\alpha^{\mathrm{exact}}$ that uses exact values of $\upost$, all with $N = 10{,}000$ outcomes.

The variance with exact values decreases with $\alpha$, and at $\alpha = 0.75$ it is about 120 times smaller than at $\alpha = 0$ for both noise variances. The variance with full reuse increases with $\alpha$, and at $\alpha = 0.75$ it is roughly 400 times the variance with exact values. \Cref{s:lin_gauss} explains both trends.

With partial reuse, the errors of the inner estimates are independent across outcomes and largely average out. The variance stays close to that with exact values up to $\alpha \approx 0.7$ for $\sigma^2_{\epsilon} = 0.5$. For $\sigma^2_{\epsilon} = 10^{-4}$, each inner estimate has a larger error, and the variance levels off as $\alpha$ increases. However, partial reuse with $M = N$ requires about $10^8$ model evaluations, compared with $10^4$ for full reuse. At equal cost, full reuse has the lower error, as shown in \cref{f:benchmark_variance}.

For $\sigma^2_{\epsilon} = 0.5$, the biases of both estimators are below $0.01$ nats in magnitude for $\alpha \leq 0.9$. For $\sigma^2_{\epsilon} = 10^{-4}$, partial reuse is nearly unbiased at $\alpha = 0$, while full reuse has a bias of $-0.04$ nats because the sample that generated each outcome is also one of its inner samples. At $\alpha = 0.75$, the biases are $-0.07$ nats with partial reuse and $-0.09$ nats with full reuse.

The independent-sampling estimator $\widehat{U}_\alpha^{\mathrm{ind}}$ is not included because it is unstable in this benchmark. Its estimate of $\upost(\design,Y)$ divides by an evidence estimate computed from $L$ separate prior samples, which is close to zero when $Y$ is far from the model outputs at all of these samples. When $\design^2\sigma^2_{\mathrm{pr}} > \sigma^2_{\epsilon}$, which holds for both cases here, the resulting expectation is infinite for any $M$ and $L$. To see this, consider the event that all $L$ model outputs lie in $[-K, K]$ for some $K > 0$, which has positive probability and is independent of $Y$ and of the $M$ samples used for the integrals. On this event, the reciprocal of the evidence estimate at $Y = y$ grows at least as fast as $\exp\bigl((|y|-K)^2/(2\sigma^2_{\epsilon})\bigr)$. It multiplies the density of $Y$ and the expected likelihood, which are both equal to $\pdf(y|\design)$ and decay as $\exp\bigl(-y^2/(2(\design^2\sigma^2_{\mathrm{pr}} + \sigma^2_{\epsilon}))\bigr)$. The product grows without bound as $|y|$ increases, and its integral over $y$ diverges. The likelihood ratio thus has infinite expectation, and so does the estimate, since $x\log x\geq x-1$. \Cref{l:variance} assumes finite second moments and therefore does not apply to independent sampling here. \Cref{l:bias} still applies for $\alpha > 0$, since it caps the estimates at a quantile.

For $\alpha > 0$, the largest estimates fall outside the lower tail, but the bias remains larger than with partial reuse. With $N = M = L = 10{,}000$ and $\alpha = 0.75$, it is $-0.015$ nats for $\sigma^2_{\epsilon} = 0.5$ and $-1.8$ nats for $\sigma^2_{\epsilon} = 10^{-4}$, compared with $-0.001$ and $-0.07$ nats with partial reuse.

\section{Details of the Sensor Placement Problem} \label{s:appendix_sensor}

\paragraph{Model evaluation}
We discretize \eqref{e:diffusion} in space with second-order finite volumes on a $100 \times 100$ grid, with fluxes only between cells outside the buildings. This gives the linear system
\begin{equation} \label{e:semidiscrete}
    \frac{\dd c}{\dd t} = Ac + s(\param), \qquad c(0) = 0,
\end{equation}
where $c(t)$ contains the cell concentrations, $s(\param)$ contains the source values, and $A$ is symmetric. Let $e$ be the vector of interpolation weights that maps the cell concentrations to the reading of a sensor at $\design$. The noise-free reading at time $T = 0.16$ is
\begin{equation} \label{e:reciprocity}
    G(\param,\design) = e^\top c(T) = \int_0^T e^\top \exp\bigl((T-t)A\bigr)s(\param) \dd t = w^\top s(\param), \qquad w = \int_0^T v(t) \dd t,
\end{equation}
where $v$ solves $\dd v/\dd t = Av$ with $v(0) = e$. One solve for $v$ therefore gives the readings for all source locations. We use the Crank--Nicolson time-marching method with a time step of $0.002$. Refining the grid to $200 \times 200$ changes $\widehat{U}_{0.75}$ by less than $0.003$ nats at four sensors we tested.

\begin{figure}[htbp]
    \centering
    \includegraphics[width=\textwidth,height=0.86\textheight,keepaspectratio]{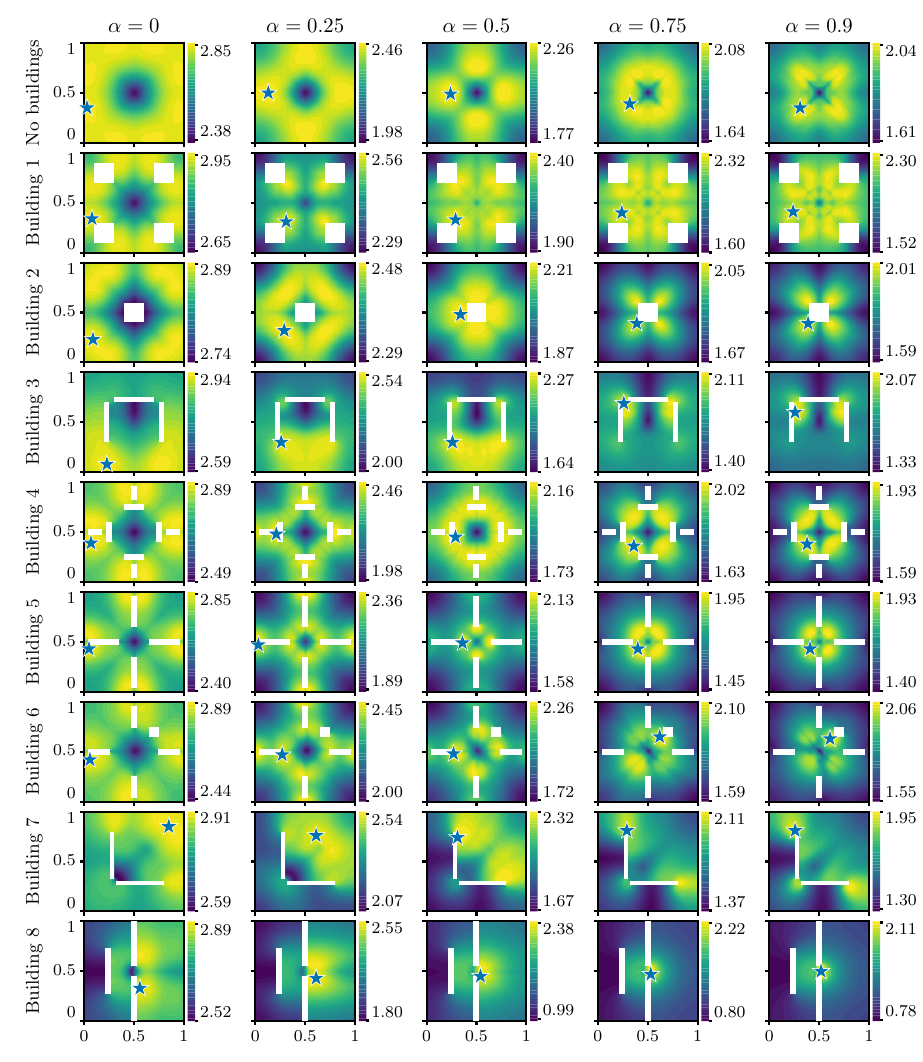}
    \caption{Estimates $\widehat{U}_\alpha(\design)$ for the nine domains and five risk levels. Stars mark the best sensor on the grid for this sample set, and white regions are buildings.}
    \label{f:sensor_maps_all}
\end{figure}

\paragraph{Selection of the sensors}
The maps in \cref{f:sensor_maps,f:sensor_maps_all} use one sample set for all sensor locations. For each criterion, we keep its 12 best grid locations that are at least $0.03$ apart, evaluate them on 10 new sample sets, and select the one with the best average. \Cref{s:sensor} uses these sensors, which can differ slightly from the maximizers in \cref{f:sensor_maps_all}. The mean--variance criterion uses the sample variance of the $N$ estimated information gains. The posterior standard deviations are estimated with the same likelihood weights as the information gains, and their CVaR uses the same $\alpha$ as the regret.

\paragraph{Bayesian optimization}
For each domain and risk level, we maximize $\widehat{U}_\alpha$ using a Gaussian process with a Mat\'ern-$5/2$ kernel. The search starts from 8 random sensors. Each of the next 32 sensors maximizes an upper confidence bound, defined as the posterior mean of the Gaussian process plus twice its standard deviation, over $5{,}000$ random candidates. The best estimate after all 40 evaluations is within $0.1\%$ of the best value on the grid of spacing $0.01$ in all 45 cases. After 20 evaluations, it is within $1\%$ in 40 cases.

\paragraph{Results for all layouts}
\Cref{f:sensor_maps_all} shows $\widehat{U}_\alpha$ for all nine domains, and \cref{t:sensor_regret_25} lists the regrets at $\alpha = 0.25$.

\begin{table}[htbp]
    \centering
    \caption{Regret $R_{0.25}$ of the optimal sensors from other criteria, in percent of the maximum CVaR-IG (last row, in nats). The standard errors are at most $0.3$ percentage points.}
    \label{t:sensor_regret_25}
    \small
    \begin{tabular}{@{}lrrrrrrrrr@{}}
    \hline
    & No & \multicolumn{8}{c}{Building} \\
    Criterion & buildings & 1 & 2 & 3 & 4 & 5 & 6 & 7 & 8 \\
    \hline
    EIG & 2.6 & 4.2 & 3.1 & 4.4 & 3.4 & 2.1 & 2.4 & 3.5 & 2.6 \\
    Mean--variance, $\lambda = 0.1$ & 1.2 & 2.8 & 1.2 & 1.6 & 1.7 & 2.1 & 1.7 & 2.5 & 0.6 \\
    Mean--variance, $\lambda = 0.5$ & 0.5 & 0.0 & 0.0 & 0.3 & 2.3 & 1.6 & 0.2 & 1.2 & 0.4 \\
    Mean--variance, $\lambda = 2$ & 1.7 & 0.0 & 1.7 & 3.8 & 2.2 & 2.2 & 0.4 & 1.0 & 2.2 \\
    Mean--variance, $\lambda = 5$ & 2.5 & 0.0 & 1.7 & 3.8 & 2.4 & 2.2 & 0.4 & 1.0 & 3.6 \\
    CVaR of posterior std. & 0.2 & 4.8 & 1.1 & 11.6 & 1.2 & 1.4 & 2.7 & 13.5 & 12.3 \\
    \hline
    Maximum $U_{0.25}$ [nats] & 2.43 & 2.57 & 2.47 & 2.52 & 2.46 & 2.37 & 2.45 & 2.54 & 2.56 \\
    \hline
    \end{tabular}
\end{table}

\section{Proofs of the main results}\label{s:proofs}

\subsection{Section~\ref{s:problem_form}. CVaR of the information gain}\label{s:proofs_continuous}

\phantomsection\label{proof:ambiguity}
\begin{proof}[Proof of \cref{p:ambiguity}]
CVaR depends only on the distribution of its argument, so \eqref{e:SQgain} applies on the joint space of $(\Param,Y)$ and gives $-\CVaR_\alpha(-X) = \inf_{w \in \mathcal{W}_\alpha}\EE[wX]$ for any integrable $X = X(\Param,Y)$. This proves \eqref{e:dual_lr} and the second equality in \eqref{e:dual_ig}. If $X$ depends only on $Y$, then the tower property, with $X(Y)$ taken out of the inner expectation, gives
\begin{equation*}
    \EE_{Y,\Param|\design}[w(\Param,Y)\,X(Y)] = \EE_{Y|\design}\bigl[\EE_{\Param|Y,\design}[w(\Param,Y)]\,X(Y)\bigr].
\end{equation*}
The averaged weight $\EE_{\Param|Y,\design}[w(\Param,Y)]$ depends on $y$ only and lies in $\mathcal{W}_\alpha$, since averaging preserves the bounds $0 \leq w \leq 1/(1-\alpha)$ and the mean $\EE[w] = 1$. Restricting the infimum to weights that depend only on $y$ cannot decrease it, and each $w \in \mathcal{W}_\alpha$ has an averaged weight that gives the same expectation, so the restriction leaves the infimum unchanged. With $X = \upost(\design,Y)$, this gives the first equality in
\begin{align*}
    \inf_{w \in \mathcal{W}_\alpha} \EE_{Y,\Param|\design}[w(\Param,Y)\,\upost(\design,Y)]
    &= \inf_{\substack{w \in \mathcal{W}_\alpha\\ w = w(y)}} \EE_{Y|\design}[w(Y)\,\upost(\design,Y)] \\
    &= \inf_{\substack{w \in \mathcal{W}_\alpha\\ w = w(y)}} \EE_{Y|\design}\bigl[w(Y)\,\EE_{\Param|Y,\design}[\uscore(\design,Y,\Param)]\bigr] \\
    &= \inf_{\substack{w \in \mathcal{W}_\alpha\\ w = w(y)}} \EE_{Y,\Param|\design}[w(Y)\,\uscore(\design,Y,\Param)].
\end{align*}
The second equality follows from \eqref{e:condexp}, and the third from the tower property, since $w(Y)$ depends only on $Y$. This expression thus proves the last equality in \eqref{e:dual_ig}.
The same argument with $\Param$ in place of $Y$ proves \eqref{e:dual_le}. Restricting the infimum in \eqref{e:dual_lr} to a subset of $\mathcal{W}_\alpha$ can only increase it, which gives the inequalities. The limit follows from $-\CVaR_\alpha(-X) \to \EE[X]$ as $\alpha \to 0$ and the equal means in \eqref{e:EIG}.
\end{proof}

\phantomsection\label{proof:order}
\begin{proof}[Proof of \cref{l:order}]
The information gain $\upost(\design,Y)$ is a KL divergence and hence is nonnegative. For $0<\alpha\leq \beta<1$, we have $1/(1-\alpha)\leq1/(1-\beta)$, so $\mathcal{W}_\alpha\subseteq\mathcal{W}_\beta$. Using \eqref{e:dual_ig} and the fact that $w=1$ belongs to $\mathcal{W}_\alpha$, we have
\begin{align*}
    U_\beta(\design) &= \inf_{w\in\mathcal{W}_\beta}\EE[w(\Param,Y)\,\upost(\design,Y)] \\
    &\leq \inf_{w\in\mathcal{W}_\alpha}\EE[w(\Param,Y)\,\upost(\design,Y)] \\
    &= U_\alpha(\design)\leq \EE[\upost(\design,Y)]= U_0(\design).
\end{align*}

Let $c= \essinf\upost(\design,Y)$. For any $\varepsilon>0$,
\[
    \PP\{c\leq \upost(\design,Y)\leq c+\varepsilon\}>0.
\]
Once $1-\alpha$ is smaller than this probability, the entire lower tail being averaged lies between $c$ and $c+\varepsilon$. Thus
\[
    c\leq U_\alpha(\design)\leq c+\varepsilon,
\]
which proves the limit as $\alpha\uparrow1$.
\end{proof}

\subsection{Section~\ref{s:num_methods}. Numerical methods}\label{s:proofs_numerical}

\phantomsection\label{proof:bias}
\begin{proof}[Proof of \cref{l:bias}]
The variational form of the estimator in Proposition~\ref{p:equiv_of_estimators} is a maximum over $\gamma$, so it is at least its value at the quantile $\gamma=\gamma^*$. Since $\max\{0,\gamma^*-x\}=\gamma^*-\min\{x,\gamma^*\}$, we have
\begin{equation*}
    \widehat{U}_\alpha(\design) \geq \gamma^*-\frac{1}{N(1-\alpha)} \sum_{i=1}^N\bigl(\gamma^*-\min\{\uposthat(\design,Y^{(i)}),\gamma^*\}\bigr).
\end{equation*}
The estimates in \eqref{e:kl_MC} are averages of terms of the form $x\log x\geq-1/e$. They are therefore bounded below by $-1/e$, and $\min\{\uposthat(\design,Y),\gamma^*\}$ is integrable. Since the pairs are identically distributed, taking expectations gives
\begin{equation*}
    \EE[\widehat{U}_\alpha(\design)] \geq \gamma^*-\frac{1}{1-\alpha}\, \EE\bigl[\gamma^*-\min\{\uposthat(\design,Y),\gamma^*\}\bigr].
\end{equation*}
The quantile form in \eqref{e:SQgain} gives the corresponding equality for the exact information gain,
\begin{equation*}
    U_\alpha(\design) = \gamma^*-\frac{1}{1-\alpha}\, \EE\bigl[\gamma^*-\min\{\upost(\design,Y),\gamma^*\}\bigr].
\end{equation*}
Subtracting the two gives \eqref{e:bias_bound}.
\end{proof}

\phantomsection\label{proof:variance}
\begin{proof}[Proof of \cref{l:variance}]
For $u=(u_1,\ldots,u_N)\in\RR^N$, let $\widehat{U}_\alpha[u]$ be the estimator \eqref{e:equiv_estimators} computed from the values $u_1,\ldots,u_N$. With $m=\lceil N(1-\alpha)\rceil$ as in \cref{p:equiv_of_estimators}, each $w_i$ is the coefficient of $u_i$ in the ordered form of \eqref{e:equiv_estimators}. Each of the $m-1$ smallest gains receives weight $1/(N(1-\alpha))$, the $m$th receives the remaining weight $\tfrac{N(1-\alpha)-m+1}{N(1-\alpha)}$, and the rest receive zero. This places as much weight as allowed on the smallest values. Therefore $\widehat{U}_\alpha[u]$ is the minimum of $\sum_{i=1}^N w_i u_i$ over all weights with $0\leq w_i\leq1/(N(1-\alpha))$ and $\sum_{i=1}^N w_i=1$.

\emph{Change in the estimator.} Let $u,u'\in\RR^N$ with $\widehat{U}_\alpha[u]\geq \widehat{U}_\alpha[u']$, and let $w$ be the minimizing weights for $u'$. These weights are also admissible for $u$, so
\begin{equation} \label{e:F_change}
    0\leq \widehat{U}_\alpha[u]-\widehat{U}_\alpha[u'] \leq \sum_{i=1}^N w_i(u_i-u_i') \leq \sum_{i=1}^N w_i|u_i-u_i'|.
\end{equation}
If $u$ and $u'$ differ only in entry $i$, then \eqref{e:F_change} gives
\begin{equation} \label{e:F_one}
    |\widehat{U}_\alpha[u]-\widehat{U}_\alpha[u']|\leq \frac{|u_i-u_i'|}{N(1-\alpha)}.
\end{equation}
In general, since the weights are nonnegative and sum to one, Jensen's inequality gives
\begin{equation} \label{e:F_all}
    \bigl(\widehat{U}_\alpha[u]-\widehat{U}_\alpha[u']\bigr)^2 \leq \sum_{i=1}^N w_i(u_i-u_i')^2 \leq \frac{1}{N(1-\alpha)}\sum_{i=1}^N(u_i-u_i')^2.
\end{equation}
Both bounds are symmetric in $u$ and $u'$, so they also hold when $\widehat{U}_\alpha[u]<\widehat{U}_\alpha[u']$.

\emph{Independent values.} Let $\tilde{u}=(\tilde{u}_1,\ldots,\tilde{u}_N)$ have independent and identically distributed entries with finite second moment. Let $\tilde{u}^{(i)}$ equal $\tilde{u}$ with entry $i$ replaced by an independent copy $\tilde{u}_i'$. By the Efron--Stein inequality~\cite{Efron1981} and \eqref{e:F_one},
\begin{equation} \label{e:F_var}
\begin{aligned}
    \Var(\widehat{U}_\alpha[\tilde{u}]) &\leq \frac{1}{2}\sum_{i=1}^N\EE\bigl[\bigl(\widehat{U}_\alpha[\tilde{u}]-\widehat{U}_\alpha[\tilde{u}^{(i)}]\bigr)^2\bigr] \\
    &\leq \frac{1}{2N^2(1-\alpha)^2}\sum_{i=1}^N\EE\bigl[(\tilde{u}_i-\tilde{u}_i')^2\bigr] = \frac{\Var(\tilde{u}_1)}{N(1-\alpha)^2},
\end{aligned}
\end{equation}
since $\EE[(\tilde{u}_i-\tilde{u}_i')^2]=2\Var(\tilde{u}_1)$. With $\tilde{u}_i=\uposthat(\design,Y^{(i)})$, this is \eqref{e:var_bound_ind}.

\emph{General case.} Let $u$ and $\hat{u}$ be the vectors with entries $\upost(\design,Y^{(i)})$ and $\uposthat(\design,Y^{(i)})$, and let $c=\EE[\uposthat(\design,Y)-\upost(\design,Y)]$ be their mean difference. Subtracting $c$ from every estimate subtracts $c$ from $\widehat{U}_\alpha[\hat{u}]$ and leaves its variance unchanged. By the triangle inequality for standard deviations,
\begin{align*}
    \sqrt{\Var(\widehat{U}_\alpha(\design))} &= \sqrt{\Var(\widehat{U}_\alpha[\hat{u}-c])} \\
    &\leq \sqrt{\Var(\widehat{U}_\alpha[u])}+\sqrt{\Var\bigl(\widehat{U}_\alpha[\hat{u}-c]-\widehat{U}_\alpha[u]\bigr)}.
\end{align*}
The entries of $u$ are independent, so taking $\tilde{u}_i=\upost(\design,Y^{(i)})$ in \eqref{e:F_var} bounds $\Var(\widehat{U}_\alpha[u])$ by $\Var(\upost(\design,Y))/(N(1-\alpha)^2)$. For the other term, \eqref{e:F_all} gives
\begin{align*}
    \Var\bigl(\widehat{U}_\alpha[\hat{u}-c]-\widehat{U}_\alpha[u]\bigr) &\leq \EE\bigl[\bigl(\widehat{U}_\alpha[\hat{u}-c]-\widehat{U}_\alpha[u]\bigr)^2\bigr] \\
    &\leq \frac{1}{N(1-\alpha)}\sum_{i=1}^N\EE\bigl[\bigl(\uposthat(\design,Y^{(i)})-c-\upost(\design,Y^{(i)})\bigr)^2\bigr] \\
    &= \frac{\Var\bigl(\uposthat(\design,Y)-\upost(\design,Y)\bigr)}{1-\alpha}.
\end{align*}
Substituting both and squaring gives \eqref{e:var_bound}.
\end{proof}

\phantomsection\label{proof:eigvar}
\begin{proof}[Proof of \cref{p:eigvar}]
\emph{Exact values.} By \eqref{e:condexp}, $\upost(\design,Y)=\EE[\uscore|Y]$, and the law of total variance gives
\begin{equation*}
    \Var(\uscore) = \Var(\upost(\design,Y)) + \EE\bigl[\Var(\uscore|Y)\bigr].
\end{equation*}
Both estimators average $N$ independent terms, so dividing by $N$ gives \eqref{e:var_gap}.

\emph{Full reuse.} Fix $i$, write $Y=Y^{(i)}$, and define the likelihood ratios $\ell_j=\pdf(Y|\Param^{(j)},\design)/\hat{\pdf}(Y|\design)$ for $j=1,\ldots,N$. Since $\hat{\pdf}(Y|\design)$ is the average of the $N$ likelihoods, $0\leq \ell_j\leq N$. With $0\log0=0$, the two estimators average the terms
\begin{equation*}
    \log\frac{\pdf(Y|\Param^{(i)},\design)}{\hat{\pdf}(Y|\design)} = \log \ell_i \qquad\text{and}\qquad \uposthat(\design,Y) = \frac{1}{N}\sum_{j=1}^N \ell_j\log \ell_j.
\end{equation*}
Let $S$ be the collection of the $N$ prior samples without their order. The samples are independent and identically distributed, so given $S$, each of them is equally likely to be the one that generated $Y$. Therefore $Y$ has density $\hat{\pdf}(y|\design)$ given $S$. By Bayes' rule, given $S$ and $Y$, the sample $\Param^{(j)}$ generated $Y$ with probability
\begin{equation*}
    \frac{\pdf(Y|\Param^{(j)},\design)}{\sum_{k=1}^N\pdf(Y|\Param^{(k)},\design)} = \frac{\ell_j}{N}.
\end{equation*}
It follows that
\begin{equation} \label{e:rb_identity}
    \EE[\log \ell_i|S,Y] = \frac{1}{N}\sum_{j=1}^N \ell_j\log \ell_j = \uposthat(\design,Y).
\end{equation}
In the same way, $\EE[\log^2 \ell_i|S,Y]$ is the average of the terms $\ell_j\log^2 \ell_j$, which are bounded for $0\leq \ell_j\leq N$, so all variances are finite.

Taking expectations in \eqref{e:rb_identity} and averaging over $i$ gives $\EE[\widehat{U}^{\mathrm{NMC}}]=\EE[\widehat{U}_0^{\mathrm{full}}]$. The law of total variance, conditioned on $S$ and $Y$, gives $\Var(\uposthat(\design,Y))\leq\Var(\log \ell_i)$, which is \eqref{e:term_var}. For the bias, we write
\begin{equation*}
    \EE[\log \ell_i] = \EE\left[\log\frac{\pdf(Y|\Param^{(i)},\design)}{\pdf(Y|\design)}\right] - \EE\left[\log\frac{\hat{\pdf}(Y|\design)}{\pdf(Y|\design)}\right].
\end{equation*}
The left-hand side and the first term on the right are finite, and hence so is the second. The first term equals $U_0(\design)$. The second equals $\EE\bigl[\DKL(\hat{\pdf}_{Y|\design}\|\pdf_{Y|\design})\bigr]$, since $Y$ has density $\hat{\pdf}(y|\design)$ given $S$.
\end{proof}

\section*{Acknowledgments}
This work was supported by the Center for Prediction, Reasoning, and
Intelligence for Multiphysics Exploration (C-PRIME), a PSAAP-IV project
funded by the U.S. Department of Energy under grant DE-NA0004264
(program manager: Dr. David Etim).
This material is based upon work supported in part by the U.S. Department
of Energy, Office of Science, Office of Advanced Scientific Computing
Research, under Award Number DE-SC0026902.
This work relates to Department of Navy awards N00014-23-1-2735 and
N00014-25-1-2411 issued by the Office of Naval Research.

\section*{Code Availability}
The code for the numerical experiments is available at \url{https://github.com/ellenmeyer/CVaR_risk_aware_BOED}.

\section*{Disclosure on AI Use}
The authors developed the original ideas, manuscript, theoretical results, and code. Claude (Anthropic) and Codex (OpenAI) were then used to revise and draft parts of the text, to search the literature and check references, to check, improve, and extend the original results and proofs, and to check and improve the original code, write additional code for the numerical experiments, and plot the results. The authors reviewed and verified all AI-assisted material. The authors assume responsibility for all content.

\bibliographystyle{unsrtnat-initials}
\bibliography{references}

\end{document}